\PassOptionsToPackage{pdfpagelabels=false}{hyperref}% the class loads hyperref before \thepage exists
\documentclass{JFM-FLM_Au}
\definecolor{mycol}{cmyk}{0,1,0,0}% the class defines it before xcolor loads
\usepackage{subcaption}
\usepackage{duckuments}
\usepackage{hyperref}
\hypersetup{
  unicode=true, 
  pdftitle={Breakdown of light-core vortices with axial shear},
  pdfauthor={Tzu-Yao Huang},
  pdfnewwindow=true, 
  colorlinks=true,  % (false,true)
  pdfborder={0 0 0},  
  linkcolor=blue,
  linktoc=all,    % (none,all) 
  citecolor=blue,
  urlcolor=blue,
  breaklinks=false,
}

\newcommand\Bo{\mbox{\textit{Bo}}}
\newcommand\Atw{\mbox{\textit{At}}}
\newcommand\Ri{\mbox{\textit{Ri}}}
\newcommand\Fr{\mbox{\textit{Fr}}}

\newcommand\e{\mathrm{e}}
\newcommand\dd{\:\mathrm{d}}
\renewcommand\d{\mathrm{d}}

\newcommand\rc{r_\mathrm{c}}
\newcommand\lv{l_\mathrm{v}}
\newcommand\lrho{\lambda_\rho}
\newcommand\lmu{\lambda_\mu}
\newcommand\rhoc{\rho_\mathrm{cor}}
\newcommand\rhos{\rho_\mathrm{sur}}
\newcommand\muc{\mu_\mathrm{cor}}
\newcommand\mus{\mu_\mathrm{sur}}
\newcommand\cpk{\chi_\mathrm{pk}}
\newcommand\ced{\chi_\mathrm{end}}
\DeclareMathOperator{\erfc}{erfc}

\lefttitle{Huang et al.}
\righttitle{Shear-driven light-core vortex breakdown}

\title{Breakdown of light-core vortices with axial shear}

\author{Tzu-Yao Huang\aff{1}, Artur K. Lidtke\aff{2}, Nicolás Valle\aff{1} \and Gabriel D. Weymouth\aff{1}}

\affiliation{\aff{1}Faculty of Mechanical Engineering (ME), Delft University of Technology, Delft, the Netherlands
\aff{2}Maritime Research Institute Netherlands (MARIN), Wageningen, the Netherlands}

\corresau{Tzu-Yao Huang, \email{T.-.Y.Huang@tudelft.nl}}

\begin{document}
\maketitle

\begin{abstract}
Noise, erosion and gas transport in marine flows largely stem from the breakdown of light-core vortices, such as ventilated vortices under breaking waves and cavitating propeller tip vortices.
We investigate the breakdown of a light-core $q$-vortex at $\Rey=10^4$ over density ratio $10^{-3}\le\lrho\le1$ and swirl number $-0.4\le q\le0$, using linear stability analysis, large eddy simulation and axially Favre-averaged energy budgets.
Breakdown is governed by the strength of the low-pressure core that confines the light phase, measured by a centrifugal Richardson number, $\Ri=q^2\Atw_\mathrm{m}$, with $\Atw_\mathrm{m}=(1-\lrho)/(\lrho+\tfrac12)$ an Atwood number including the added mass of a gas parcel.
The density jump creates a ``coil'' mode instability at the interface for small $\Ri$, whereas a helical ``ridge'' mode just outside the interface dominates at higher $\Ri$. 
Where the two compete, hairpin vortices form at crossings of their waves. 
The instabilities turn the shear energy of the axial flow, $E_\mathrm{shear}$, into turbulence that expels the gas.
A turbulent Froude number, $\Fr=\sqrt{E_\mathrm{shear}/\Ri}$, weighs this energy against the low-pressure core strength and predicts the peak expelled fraction over three decades.
Once the turbulence decays, the low-pressure core can recapture expelled gas, depending on $\Ri$ alone.
A strong low-pressure core thus protects an air core even under strong shear: at a peak swirl of a quarter of the axial jet velocity, the core expels under 1\% of its gas and recaptures over 90\% of that.
As $\Fr$ and $\Ri$ need only the base flow, they underpin a model for vortex gas transport in marine flows.
\end{abstract}


\section{Introduction}

% The object and why it matters
Vortices whose core is lighter than the surrounding fluid are common in marine flows: 
cavitating tip and hub vortices trail propellers \citep{penningsDynamicsIsolatedVortex2015a,yeDynamicsCavitatingTip2023,lakNumericalStudyOscillatory2024,knisterNonlinearInteractionPair2026}, 
vortices close supercavities \citep{karn2016}, 
ventilated vortices trail surface-piercing hydrofoils \citep{harwoodVentilatedCavitiesSurfacepiercing2016}, 
and air-filled vortices form under breaking waves \citep{lubinNumericalSimulationsThreedimensional2015}.
They also arise in process technology, as cavitating vortices in Venturi tubes \citep{soyamaRevealingOriginsVortex2023} and as the gas core of gas--liquid vortex reactors \citep{ouyangLiquidHydrodynamicsGasliquid2021}.
A coherent cavity radiates tonal noise \citep{arndtSingingVortex2015}, whereas one that breaks down may erode nearby surfaces \citep{terwisga2009} and disperse gas bubbles into the surrounding liquid, where they drive gas--liquid mass transfer \citep{deike2022} and may radiate broadband noise \citep{smithUnderwaterRadiatedNoise2022}.
The objective of the present work is to determine how a light-core vortex breaks down and to track the gas phase.

% What breakdown means here, and the canonical model
Vortex breakdown covers several phenomena. % breakd the ref.
Its classical axisymmetric and spiral forms are abrupt changes of structure with a stagnation point on the axis \citep{hallVortexBreakdown1972,lucca-negroVortexBreakdownReview2001}.
A columnar vortex can also break down through its own instabilities \citep{leibovichVortexStabilityBreakdown1984}, which grow, saturate and turn the column turbulent \citep{ragabNumericalSimulationVortices1995,delbende2005,duraisamyEvolutionIsolatedTurbulent2008}.
The wavy interfaces of several of the vortices above suggest that light-core vortices follow this second route \citep{penningsDynamicsIsolatedVortex2015a,karn2016,liuDynamicsSurfaceStability2019}.
We study this route with the $q$-vortex, which combines a Lamb--Oseen swirl with a Gaussian axial jet and is the canonical model of a trailing tip vortex \citep{batchelor1964,lessenStabilityTrailingLine1974}.

% Single phase: swirl against shear
In a single fluid, the stability of the $q$-vortex is an interplay between its swirl and its axial shear.
Rotation alone is stable when the circulation increases outward \citep{rayleighDynamicsRevolvingFluids1917}, as it does in a Lamb--Oseen vortex.
The jet destabilises the column, which stays unstable unless the swirl is strong \citep{lessenStabilityTrailingLine1974,mayerViscousInviscidInstabilities1992a}.
% Even in the strongly swirling regime, however, the column remains susceptible to weak viscous modes \citep{fabreViscousInstabilitiesTrailing2004}.
\citet{howardHydrodynamicHydromagneticStability1962} and \citet{leibovichSufficientConditionInstability1983} cast this contest as a centrifugal Richardson number, the analogue of the Richardson number of stratified shear flows \citep{synge1933stability,milesStabilityHeterogeneousShear1961}.

% Two phases: a light core reverses the sign
A density jump at the interface changes the balance of shear and swirl, because the two fluids feel different centrifugal forces.
Most two-phase studies concern a core heavier than the surrounding fluid, in a vortex \citep{sipp2005} or a swirling liquid jet \citep{xuSwirlingInstabilityViscous2024}.
The centrifugal force then flings the heavy core outward through the surrounding fluid, so the interface is centrifugally unstable \citep{sipp2005,jolyRayleighTaylorInstability2005}.
In a light core the sign reverses: the centrifugal acceleration acts as a gravity pointing outward, so the core sits above the heavy fluid, like air above water, and the interface is stable.
The shear of the swirl cannot destabilise it either: that requires the vorticity to drop sharply close to the interface \citep{dixit2011}, and the Gaussian vorticity of the Lamb--Oseen swirl has no such drop.
The interface therefore carries stable waves, such as the cavity waves measured on tip vortices \citep{penningsDynamicsIsolatedVortex2015a}.
However, little is known about how a strong axial shear alters these waves and how the column then breaks down.

% Coherent structures
As we show below, the turbulence that follows breakdown is organised by coherent structures.
In wall turbulence, the building blocks are hairpin vortices, which form over randomly placed streaks and regenerate in packets \citep{zhouMechanismsGeneratingCoherent1999,adrianHairpinVortexOrganization2007}.
Hairpin-like structures also appear when single-phase vortices become turbulent \citep{duraisamyEvolutionIsolatedTurbulent2008}, and \citet{yeDynamicsCavitatingTip2023} postulate them on a cavitating tip vortex.
However, it remains unclear how the instability waves, the swirl and the shear of a light-core vortex create and arrange such structures.

% The fate of the gas
Once the column breaks down, the light core resembles the air above a turbulent free surface, with the centrifugal force in place of gravity.
At a free surface, turbulence entrains air only where its kinetic energy overcomes gravity and surface tension \citep{brocchiniDynamicsStrongTurbulence2001}.
A turbulent Froude number measures this kinetic energy against gravity: below a critical value no air is entrained, and above it the entrainment rate grows as $\Fr^2$ \citep{yuNumericalInvestigationShearflow2019}.
A circulation-flux Froude number sets the same kind of threshold for a single vortex rising to the surface \citep{hendricksonModellingEntrainmentVolume2022}, and a turbulent Froude number of the near-surface flow marks where the sizes of the entrained bubbles follow a single scaling \citep{gayloSizeDistributionLarge2025}.
Part of the entrained air then returns to the surface by degassing, at a rate set by whether buoyant rise or turbulent advection dominates \citep{gayloEffectDegassingBubble2024}.
The pressure gradient of a vortex likewise draws bubbles toward its axis and captures them \citep{oweis2005,huangRolesIndividualForce2024}.
However, these studies concern a free surface under gravity or single bubbles.
No study has yet quantified the counterparts of entrainment and degassing in a breaking light-core vortex: how much gas it expels, and how much of that gas it recaptures.

% Questions
These gaps leave three questions.
First, which physical mechanisms break down a light-core vortex, and how do the density ratio and the swirl select different modes of instability (\S\ref{sec:anatomy})?
Second, which coherent structures form as the instabilities interact, and how (\S\ref{sec:hairpin})?
Third, how much gas does the vortex expel, how much of the gas is recaptured, and can a centrifugal Richardson number and a turbulent Froude number predict them (\S\ref{sec:interface})? 
We address these questions using linear stability analysis and implicit large-eddy simulations of a periodic light-core $q$-vortex at $\Rey=10^4$ over 49 combinations of density ratio and swirl number.
We follow the breakdown from its onset to the fate of the gas with a viscous two-phase linear stability analysis, axially Favre-averaged energy budgets and the expelled fraction of gas (\S\ref{sec:method}).
%We neglect surface tension and gravity, so the swirl alone holds the gas in the core.
Section~\ref{sec:conclude} summarises the findings and their implications.

\section{Problem definition and methodology}\label{sec:method}

\begin{figure}
    \centering
    \includegraphics{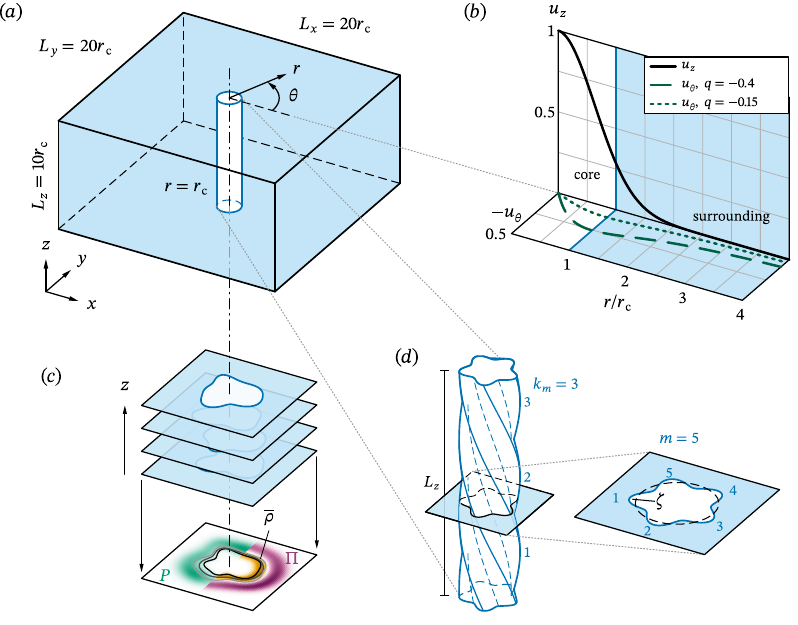}
    \caption{
    Set-up and analysis tools of \S\ref{sec:method}.
    (a) Triply periodic domain, $L_x\times L_y\times L_z=20\rc\times20\rc\times10\rc$, with the light core $r\le\rc$ (white) in the heavy surrounding fluid (blue), in Cartesian $(x,y,z)$ and cylindrical $(r,\theta,z)$ coordinates.
    (b) Base flow along the radial ray marked in (a): the axial velocity $u_z$ and the swirl $-u_\theta$ for $q=-0.4$ and $-0.15$, on perpendicular planes and to the same scale.
    (c) Axial Favre averaging collapses the horizontal slices along the homogeneous direction $z$ onto one plane, shown with a contour of the mean density $\overline{\rho}$ over the shear production $P$ (left) and the pressure work $\Pi$ (right).
    (d) A linear normal mode displaces the interface with $m_z$ waves along $L_z$ and $m_\theta$ crests around the core, here $(m_\theta,m_z)=(5,3)$.
    Panels (c) and (d) are schematic.}
    \label{fig:MethodSketch}
\end{figure}

This section defines a periodic light-core $q$-vortex (\S\ref{sec:setup}) and describes our numerical approach, a sharp-interface implicit large-eddy simulation (\S\ref{sec:numerics}).
Each stage of the breakdown is analysed with its own tool (figure~\ref{fig:MethodSketch}): a linear stability analysis identifies the modes that start it (\S\ref{sec:LSAmethod}), axially Favre-averaged energy budgets follow its energy once these modes saturate (\S\ref{sec:favre}), and the expelled fraction measures what happens to the gas during and after breakdown (\S\ref{sec:chi}).

\subsection{Flow field and parameters}\label{sec:setup}
The base flow is the $q$-vortex \citep{batchelor1964,lessenStabilityTrailingLine1974}, a Lamb--Oseen swirl around a Gaussian axial jet,
\begin{align}
    u_\theta &= \frac{q}{r}\left(1-\e^{-r^2}\right), \label{eq:qutheta} \\
    u_z &= \e^{-r^2}, \label{eq:quz}
\end{align}
with $u_r=0$ (figure~\ref{fig:MethodSketch}(a,b)).
Lengths are scaled by the vortex length $\lv=1$, velocities by the peak jet velocity $U=1$ and time by $\lv/U=1$.
The swirl number $q$ measures the strength of the swirl relative to the axial jet: the peak swirl velocity is $0.64|q|U$.
The light core fills $r\le\rc$, with the interface at the radius of maximum swirl, $\rc\approx1.12\lv$.
The core and the surrounding fluid have densities $\rhoc<\rhos$ and dynamic viscosities $\muc$ and $\mus$.
We call the light fluid of the core ``gas'' at every density ratio hereinafter.

We neglect surface tension and gravity, so only the low-pressure core holds the gas inside. %: the low pressure acts as a centrifugal potential well, whose depth is derived in \S\ref{sec:ExpModel}.
Both are weak against the centrifugal acceleration of the swirl, $u_\theta^2/\rc$ at the interface.
At a free surface, gravity rather than surface tension controls air entrainment when the Bond number exceeds one \citep{yuNumericalInvestigationShearflow2019}.
With the centrifugal acceleration in place of gravity, and the cavity radius as the length scale, the Bond number of the core is $\Bo=\Delta\rho\,u_\theta^2\rc/\gamma$, with $\gamma$ the surface tension coefficient.
For the model-scale cavitating tip vortex of \citet{penningsDynamicsIsolatedVortex2015a}, with $\rc=2.3$\,mm and $u_\theta=4.6$\,m\,s$^{-1}$ at the interface, $\Bo\approx680$, in line with their finding that surface tension barely affects the cavity waves, and the centrifugal acceleration is about $940g$.
At full scale, $\Bo$ grows further with the size of the vortex.
Surface tension is negligible at the scale of the cavity but not at the Hinze scale, where it balances the turbulent stresses that break bubbles up \citep{hinze1955}.
Without surface tension, the gas in our simulations breaks into ever smaller bubbles until the grid stops it, so the grid spacing acts as a numerical Hinze scale \citep{hendricksonWakeThreedimensionalDry2019}.
Both scales stop the breakup at a finite bubble size.
This could change how much gas returns to the core at late times, but should not change the breakdown or the amount of gas it throws out of the core, both of which are set at the scale of the cavity.

The problem is then set by four parameters: the density ratio $\lrho=\rhoc/\rhos$, the viscosity ratio $\lmu=\muc/\mus$, the swirl number $q$, and the Reynolds number $\Rey=\rhos U\lv/\mus$.
We fix $\Rey=10^4$, comparable to the simulations of \citet{ragabNumericalSimulationVortices1995} and \citet{lakNumericalStudyOscillatory2024}.
We vary $\lrho\in\{10^{-3},10^{-2},0.1,0.3,0.5,0.7,1\}$ and $q\in\{0,-0.1,-0.15,-0.2,-0.25,-0.3,-0.4\}$, 49 cases in all, and tie the viscosity to the density by $\lmu=\min(1,10\lrho)$.
For $\lrho\le0.1$ the kinematic viscosity of the core is then ten times that of the surrounding fluid, near the air--water value, while heavier cores are never more viscous than the surrounding fluid.
At $\lrho=1$ the cases degenerate to single-phase flow, with the interface as a passive tracer.

The vortex lies on the axis of a triply periodic box of $L_x\times L_y\times L_z=20\rc\times20\rc\times10\rc$.
The swirl is set to zero beyond $r=9.5\rc$ to minimize the influence from the box edges.
The instabilities grow from a random perturbation: we multiply each velocity component in each cell by $1+\epsilon$, with $\epsilon$ uniform on $[0.0025,0.0050]$, which seeds every mode with a perturbation of $\pm0.125\%$.
We simulate each case to $t=900$, by which time the expelled fraction has settled in all cases except for $q=-0.4$. In that case, turbulence grown at the box edges dominates the cross-section budgets from $t\approx500$ and reaches the core at $t\approx740$, so we analyse the budgets to $t=500$ and the expelled fraction to $t=700$.

\subsection{Governing equations and numerical method}\label{sec:numerics}
We treat the two incompressible, immiscible fluids as one fluid with variable properties,
\begin{align}
    \partial_i u_i &= 0, \\
    \partial_t \rho +\partial_j (\rho u_j) &= 0, \\
    \partial_t (\rho u_i) + \partial_j (\rho u_j u_i) &= -\partial_i p + \Rey^{-1}\partial_j \left[\mu(\partial_i u_j + \partial_j u_i)\right],
\end{align}
where $\rho=f+(1-f)\lrho$ and $\mu=f+(1-f)\lmu$ follow from the volume fraction $f$ of the surrounding fluid in each cell.

% These simulations must follow the flow from small linear waves to shed bubbles at large density ratios, about $10^{-3}$ for air in water and below $10^{-4}$ for vapour in reality, where velocity-based formulations lose robustness \citep{desjardinsMethodsMultiphaseFlows2010}.
% Consistent mass--momentum (CMOM) transport \citep{rudmanVolumetrackingMethodIncompressible1998} conserves momentum and the semi-discrete kinetic energy \citep{mirjaliliConsistentEnergyconservingMomentum2021,valleConservationEnergyDirect2023,zouFullyConservativeScheme2026}, but unable to reconcile with the sharp interface \citep{arrufatMassmomentumConsistentVolumeofFluid2021}.
% The Synchronized Donor Region of Momentum flux (SynDRoM) further resolve the issue by further synchronizing the mass and momentum fluxes \citep{huang2026}, as we will apply the numerical method.

Two properties of the numerical scheme are of utmost importance here.
First, the expelled fraction is a ratio of gas volumes, so the numerics must conserve its volume.
To achieve this, the conservative volume-of-fluid method \citep{weymouthConservativeVolumeofFluidMethod2010} is used; it advects $f$ with a sharp planar interface in each cell and conserves the volume of each fluid to machine precision.
Second, the sharp momentum jump across the interface must be handled robustly during the vortex breakdown.
The extreme jump across the interface at large density ratios has been well documented to degrade the accuracy and robustness of conventional momentum transport \citep{desjardinsMethodsMultiphaseFlows2010,arrufatMassmomentumConsistentVolumeofFluid2021,mirjaliliConsistentEnergyconservingMomentum2021}.
The synchronised donor region of momentum flux (SynDRoM) \citep{huang2026} transports momentum with the mass flux, consistently and synchronously, which conserves momentum and bounds the kinetic energy without spurious oscillations at the interface.
Away from the interface, the momentum flux uses the Koren limiter, whose numerical dissipation acts as the subgrid model of an implicit large-eddy simulation (iLES), an approach that \citet{hendricksonWakeThreedimensionalDry2019} also use and verify for energetic multiphase turbulence.
In mixed cells, the bounded kinematic viscosity of \citet{huang2026} avoids the unphysically high kinematic viscosity produced by inconsistent interpolations of density and dynamic viscosity.
The solver builds on WaterLily.jl \citep{weymouthWaterLilyjlDifferentiableBackendagnostic2025} and InterfaceAdvection.jl \citep{Huang2024InterfaceAdvection}, and advances in time with an explicit, momentum-weighted, second-order Runge--Kutta scheme at a CFL-limited step \citep{yuTheoreticalNumericalStudy}; \citet{huang2026} gives further details.

The domain is covered by a uniform grid of $N_x=N_y=2N_z=512$ cubic cells, or 51.2 cells per core diameter, chosen from the convergence study of Appendix~\ref{appen:Grid}.
Because the breakdown is chaotic, a single simulation is too sensitive to its random perturbation to be compared between grids.
Appendix~\ref{appen:Grid} therefore compares ensembles of 20 simulations at each of $N=128$ to 640 for $q=-0.15$ and $\lrho=10^{-2}$, and checks the convergence of the budget terms of \S\ref{sec:favre} at $N=512$.
% At $N=512$ the numerical dissipation lowers the effective Reynolds number to $0.67\Rey$ at breakdown.

\subsection{Linear stability analysis}\label{sec:LSAmethod}
The breakdown starts with the linear growth of the seeded perturbation, so we identify its modes with a linear stability analysis of the frozen base flow (\ref{eq:qutheta})--(\ref{eq:quz}) at the same $\Rey$, $\lrho$ and $\lmu$ \citep{khorramiApplicationSpectralCollocation1989,xuSwirlingInstabilityViscous2024}.
The velocity and pressure perturbations and the interface displacement $\zeta$ take the normal-mode form
\begin{align}
    \{\mathfrak{u}_r,\mathfrak{u}_\theta,\mathfrak{u}_z,\mathfrak{p}\} = \{F(r),G(r),H(r),Q(r)\}\,\e^{\mathrm{i}(\alpha z+m_\theta\theta-\sigma t)}&, \nonumber \\
    \zeta = \zeta_0\,\e^{\mathrm{i}(\alpha z+m_\theta\theta-\sigma t)}& \quad \text{at} \;\; r=\rc, \label{eq:LSAmodesM}
\end{align}
where $F$, $G$, $H$ and $Q$ are the radial profiles of the mode, and $\sigma$ is its complex frequency, whose imaginary part $\sigma_i$ is the growth rate.
The periodic box admits only axial wavenumbers $\alpha=2\pi m_z/L_z$, with $m_z$ the integer number of axial waves, and $m_\theta$ is the azimuthal wavenumber (figure~\ref{fig:MethodSketch}(d)).
Each fluid is discretised by Chebyshev collocation, and the two are coupled at $r=\rc$ by continuity of velocity, the kinematic condition and the stress balance; we solve for every $(m_\theta,m_z)$ that fits the box.
% The unstable modes fall into three families, characterised by where they live so that they can be recognised in the simulations.
% Core modes peak inside the core and barely move the interface.
% Coil modes displace the interface itself, with fewer azimuthal than axial waves.
% Ridge modes peak in the surrounding fluid just outside the interface, with more azimuthal than axial waves.
Appendix~\ref{appen:LSA} details the implementation, maps the growth rate of each family of modes over the density ratio and the swirl number, and verifies the numerical scheme against the predicted growth rates of single seeded modes.

\subsection{Axially Favre-averaged energy budgets}\label{sec:favre}
Once the modes saturate, we follow the energy of the breakdown with budgets averaged along the axis, the homogeneous direction of the periodic column.
The average splits the flow into a two-dimensional mean flow in the $(x,y)$ plane and fluctuations about it (figure~\ref{fig:MethodSketch}(c)).
With variable density, the natural mean is the density-weighted (Favre) mean, $\overline{\rho}\widetilde{\phi}=\overline{\rho\phi}$, which preserves momentum; the overbar averages over $z$, and $\phi''=\phi-\widetilde{\phi}$.
It splits the kinetic energy into a mean part, MKE, and a turbulent part, TKE (Appendix~\ref{appen:Favre}).
Over the periodic cross-section the transport terms integrate to zero.
Writing $\langle\phi\rangle=\int\phi\dd{A}$ for the integral of a field over its cross-section, only the sources remain,
\begin{align}
    \frac{\d\langle\mathrm{MKE}\rangle}{\d t}
    &= -\langle P\rangle - \langle\Pi\rangle - \langle\mathcal{C}\rangle - \langle\overline{\rho}\varepsilon_m\rangle, \\
    \frac{\d\langle\mathrm{TKE}\rangle}{\d t}
    &=\phantom{-} \langle P\rangle + \langle\Pi\rangle - \langle\mathcal{C}\rangle - \langle\overline{\rho}\varepsilon\rangle,
\end{align}
where $\mathcal{C}$ is the cross-dissipation of the mean and fluctuating strains, and $\varepsilon_m$ and $\varepsilon$ are the dissipation rates.
The other two terms carry the physics of interest.
The shear production feeds the turbulence from the mean shear,
\begin{align}
    P=-\overline{\rho}\,\widetilde{u_i''u_\beta''}\,\partial_\beta\widetilde{u}_i,
\end{align}
with $\beta\in\{x,y\}$.
The pressure work exchanges energy with the centrifugal potential,
\begin{align}
    \Pi = -\overline{u_\beta''}\,\partial_\beta\overline{p} = \overline{\rho' u_\beta'}\,\frac{\partial_\beta\overline{p}}{\overline{\rho}},
\end{align}
where primes denote fluctuations about the plain $z$-average.
Since $\partial_\beta\overline{p}/\overline{\rho}$ is the outward centrifugal acceleration of the mean swirl, $\Pi$ is a centrifugal buoyancy flux: it is negative when the turbulence expels gas from the core, and positive when the light core recaptures it.
All terms are computed at every time step from the fields of the solver.

The budgets are grid-converged at $N=512$ (Appendix~\ref{appen:Grid}): the rates of change of $\langle\mathrm{MKE}\rangle$ and $\langle\mathrm{TKE}\rangle$ collapse, and the peak of $\langle P\rangle$ is within 5\% of its converged limit.
$\langle\Pi\rangle$ has a larger relative error only because its peak is about 50 times smaller than that of $\langle P\rangle$; its absolute error is a tenth of that of $\langle P\rangle$, so $\langle\mathrm{MKE}\rangle$ and $\langle\mathrm{TKE}\rangle$ still converge.

\subsection{Expelled fraction}\label{sec:chi}
The budgets show where the energy goes; to measure where the gas goes, we use the expelled fraction, the share of the gas beyond a capture radius $r_\mathrm{cap}$ from the vortex axis,
\begin{align}
    \chi(t) = \frac{1}{V_0}\int_{r>r_\mathrm{cap}} (1-f) \dd{V},
\end{align}
where $V_0$ is the initial volume of the core.
We take $r_\mathrm{cap}=1.3\rc$, so that waves on an intact interface are not counted; if the gas mixed uniformly through the box, $\chi$ would reach $b=1-\pi r_\mathrm{cap}^2/(L_xL_y)=0.987$.
We characterise each case by two time averages of $\chi$, which smooth out its fluctuations as gas crosses $r_\mathrm{cap}$ back and forth.
The peak expelled fraction $\cpk$ is the maximum of $\chi$ averaged over centred windows of 50 time units, and the final expelled fraction $\ced$ is its average over the last 50 time units.
Section~\ref{sec:interface} models $\cpk$ and examines the dispersed share $\ced/\cpk$, the part of the expelled gas that the core does not recapture.

\section{Flow structures of the breakdown} \label{sec:flow}

This section describes the flow structures of the breakdown, from the linear instabilities that start it to the turbulence they produce.
Section~\ref{sec:anatomy} traces the breakdown through three exemplar cases: in two, modes of different instability families break the interface, and in the third the interface holds while only the surrounding fluid transitions to turbulence.
Section~\ref{sec:hairpin} then shows how two families of instability arrange the hairpin vortices of the turbulence when they grow at similar rates.

\subsection{Anatomy and taxonomy of the breakdown}\label{sec:anatomy}

\begin{figure}
    \centering
    \includegraphics[width=0.99\linewidth]{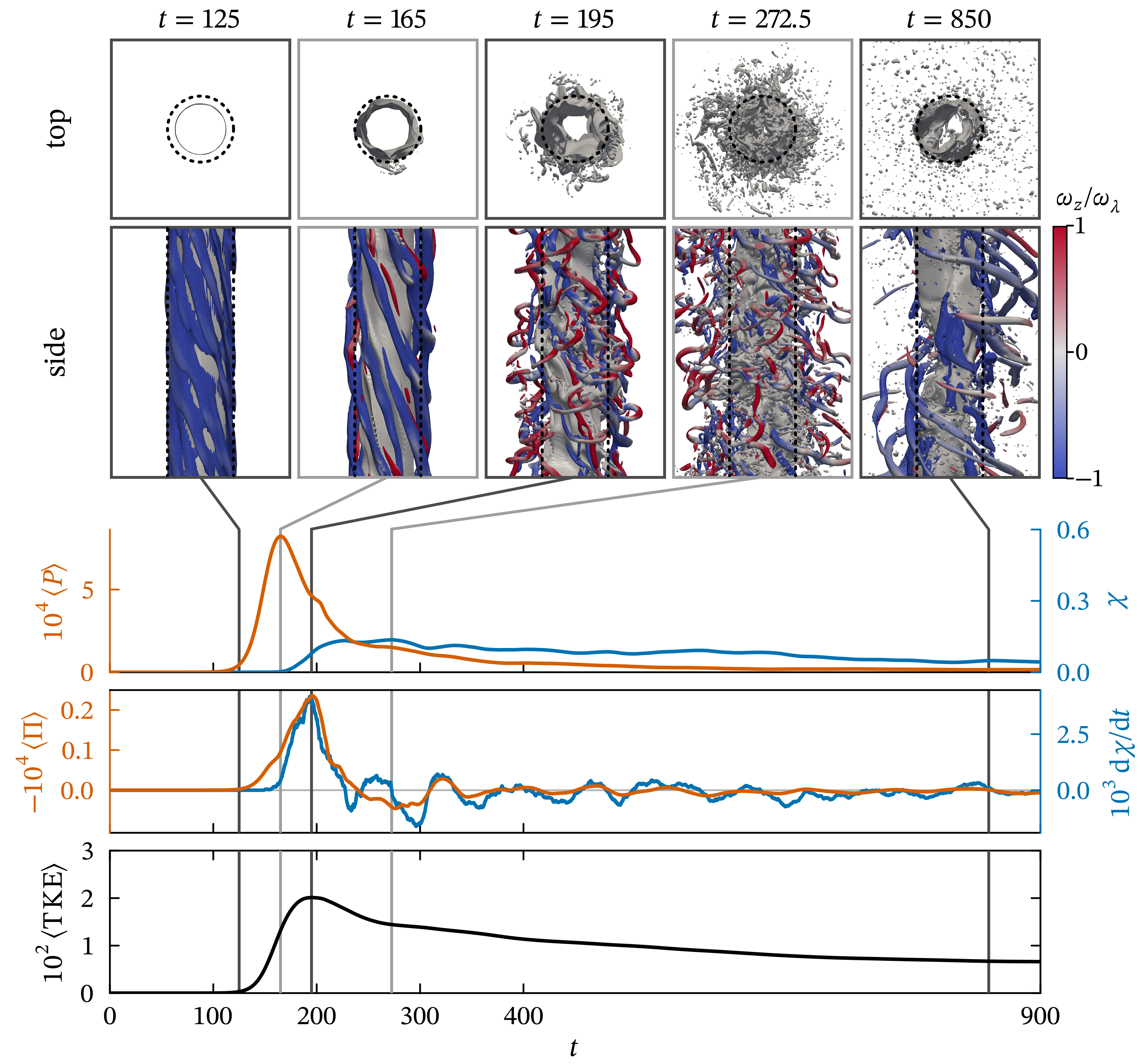}
    \caption{
    Breakdown of case R ($q=-0.15$, $\lrho=10^{-2}$), led by the ridge mode. Dotted lines mark the capture radius $r_\mathrm{cap}$.
    Top: the interface ($f=0.5$, grey) viewed along the axis.
    Side: the interface within $r\le4$ over the full height, with the vortex tubes of the surrounding fluid: the $\lambda_2$ isosurface enclosing the 3\% of the surrounding fluid within $r\le4$ with the most negative $\lambda_2$, coloured by $\omega_z/\omega_\lambda$, with $\omega_\lambda=2\sqrt{-\lambda_{2,\mathrm{iso}}}$.
    % Both views span $|x|\le4$.
    Lower panels: the cross-section integrals of the shear production, $\langle P\rangle$, of the pressure work, $-\langle\Pi\rangle$, and of the TKE, $\langle\mathrm{TKE}\rangle$, with the expelled fraction $\chi$ and its rate $\d\chi/\d t$ on the right axes.
    Vertical lines mark the frames: ridge strands ($t=125$), the peak of $\langle P\rangle$ (165), hairpin vortices at the peak of $-\langle\Pi\rangle$ (195), the peak of $\chi$ (272.5) and recapture (850).}
    \label{fig:VortexLifeRidge}
\end{figure}

\begin{figure}
    \centering
    \includegraphics[width=0.99\linewidth]{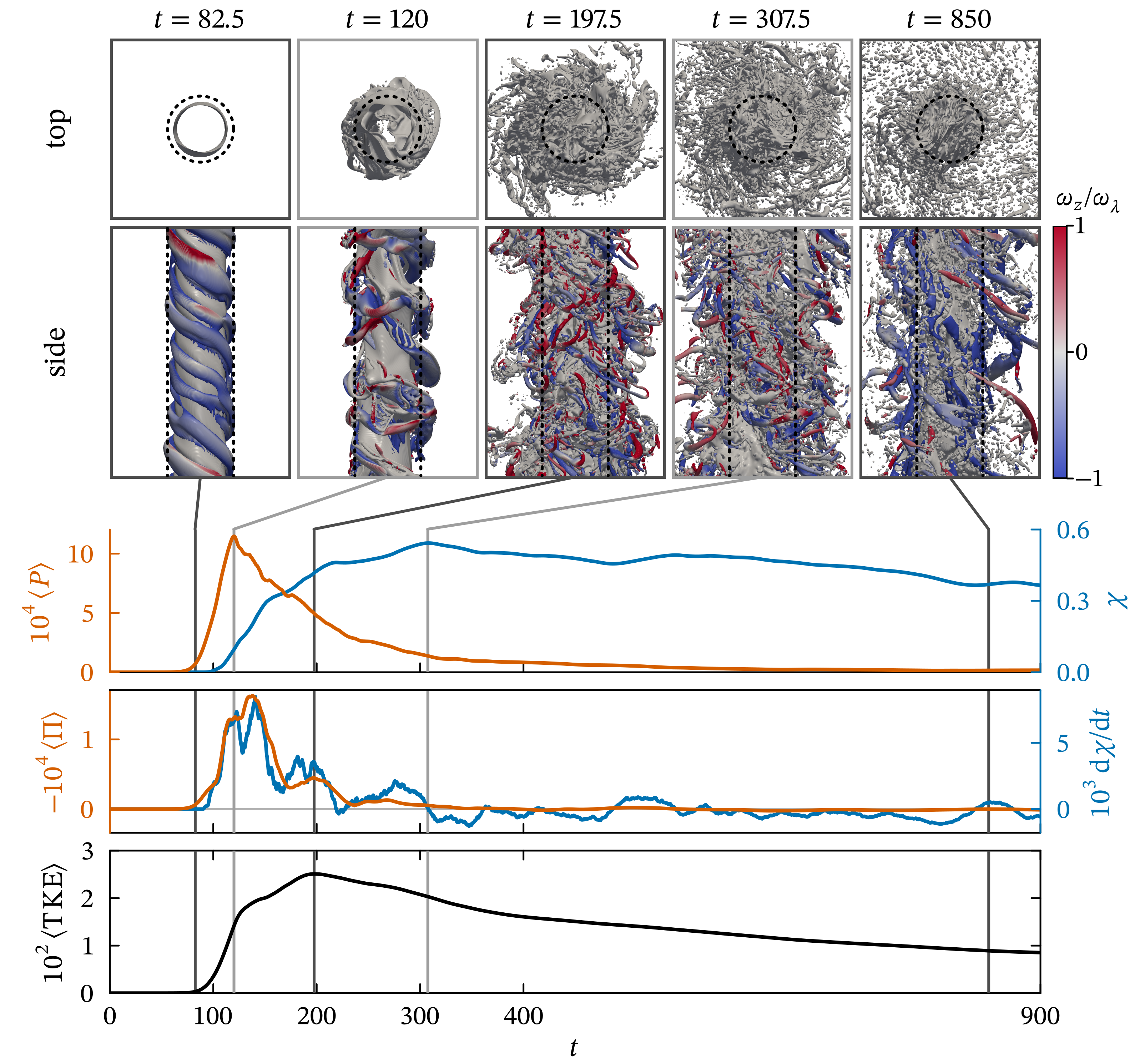}
    \caption{Breakdown of case C ($q=-0.15$, $\lrho=10^{-1}$), led by the coil mode, arranged as in figure~\ref{fig:VortexLifeRidge}: coil waves ($t=82.5$), the peak of $\langle P\rangle$ (120), the peak of $\langle\mathrm{TKE}\rangle$ (197.5), the peak of $\chi$ (307.5) and the late state (850).}
    \label{fig:VortexLifeCoil}
\end{figure}

\begin{figure}
    \centering
    \includegraphics[width=0.99\linewidth]{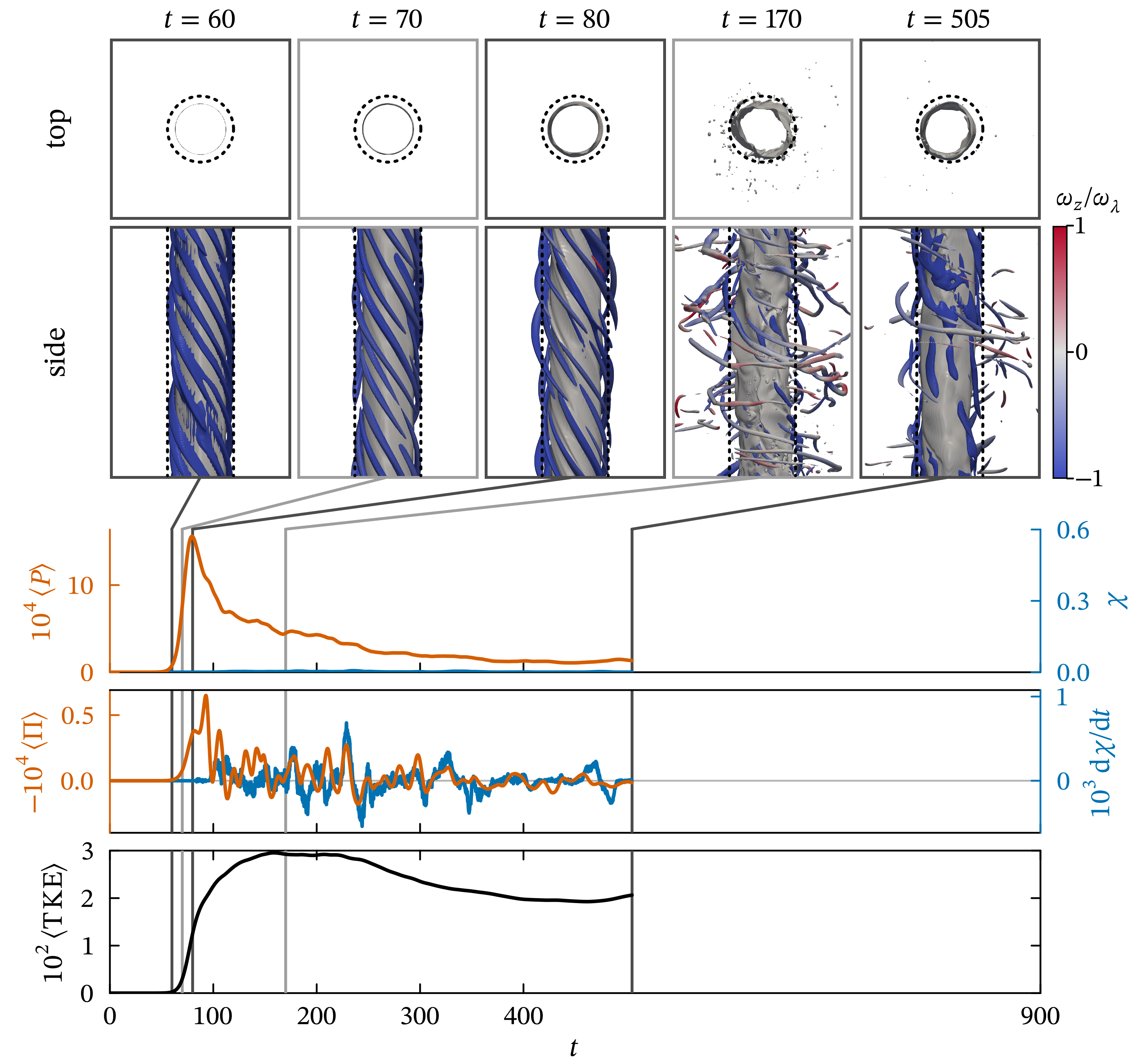}
    \caption{Evolution of case S ($q=-0.4$, $\lrho=10^{-2}$), arranged as in figure~\ref{fig:VortexLifeRidge}: the surrounding fluid transitions to turbulence while the interface stays intact. Frames: ridge strands ($t=60$), the rise of $\langle P\rangle$ (70) and its peak (80), the turbulent surrounding fluid near the peak of $\langle\mathrm{TKE}\rangle$ (170), and $t=505$, after which turbulence grown at the box edges dominates the budgets.}
    \label{fig:VortexLifeStable}
\end{figure}

\begin{figure}
    \centering
    \includegraphics[width=\linewidth]{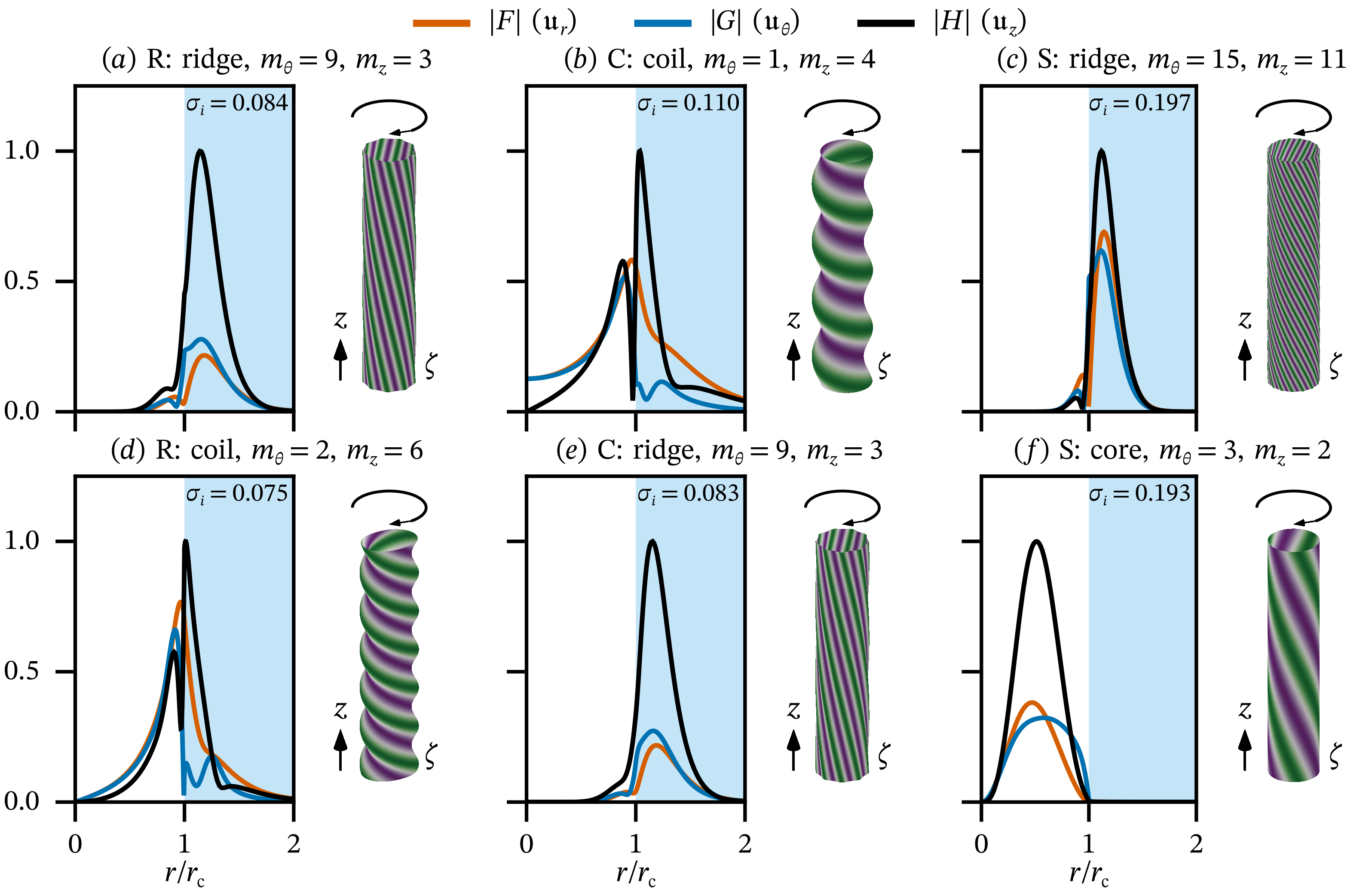}
    \caption{The fastest two modes for R (a,d), C (b,e) and S (c,f): the amplitudes $|F|$, $|G|$ and $|H|$ of $\mathfrak{u}_r$, $\mathfrak{u}_\theta$ and $\mathfrak{u}_z$ (\ref{eq:LSAmodesM}) against $r/\rc$, scaled by the largest of the three, with the surrounding fluid shaded; and the interface displacement $\zeta$ on the column (green crests, purple troughs). Arrows give the sense of the base flow's swirl. The steep changes just inside $\rc$ are thin viscous layers in the core.}
    \label{fig:LSACaseShapes}
\end{figure}

In every case, the breakdown starts with a linear stage, enters a nonlinear stage as the modes saturate and roll up, and later in that stage forks into two branches.
If the interface yields to the saturated modes, the turbulence breaks it and expels gas from the core, and the core later recaptures part of this gas as the turbulence decays.
If the interface resists them, only the surrounding fluid transitions to turbulence, and the core keeps its gas.
% The two branches are the ends of a continuum, along which the peak expelled fraction varies smoothly (\S\ref{sec:test}).

We follow this path through three exemplary cases that differ in one parameter at a time: case R at $(q,\lrho)=(-0.15,10^{-2})$, case C at $(-0.15,10^{-1})$ and case S at $(-0.4,10^{-2})$.
Cases R and C share the swirl number but differ in density ratio, and both break down (figures~\ref{fig:VortexLifeRidge} and~\ref{fig:VortexLifeCoil}).
Case S has the density ratio of case R but a stronger swirl, and its interface stays intact while the surrounding fluid transitions to turbulence (figure~\ref{fig:VortexLifeStable}).

The leading modes of the three cases fall into three families, which differ in where their perturbation velocity peaks relative to the interface (figure~\ref{fig:LSACaseShapes}).
Ridge modes peak in the surrounding fluid just outside the interface, with generally more azimuthal than axial waves (figure~\ref{fig:LSACaseShapes}a,c,e).
Coil modes displace the interface itself, with fewer azimuthal than axial waves (figure~\ref{fig:LSACaseShapes}b,d).
Core modes peak inside the core and have minimal interaction with the surrounding fluid (figure~\ref{fig:LSACaseShapes}f).
Appendix~\ref{appen:LSA} maps the leading family over all 49 cases: the coil and ridge families lead in light cores, and the core family overtakes them in heavier cores.

In the linear stage, the randomly seeded perturbation grows into the fastest modes of the stability analysis, and the first structures of the simulations take their shapes.
In cases R and S, the fastest mode is a ridge mode, $(9,3)$ and $(15,11)$ respectively, which barely moves the interface (figure~\ref{fig:LSACaseShapes}a,c); accordingly, helical strands of negative $\omega_z$ form along the ridge crests, outside an interface that stays round ($t=125$ in figure~\ref{fig:VortexLifeRidge} and $t=60$ in figure~\ref{fig:VortexLifeStable}).
In case C, the fastest mode is the coil mode $(1,4)$, which displaces the interface itself (figure~\ref{fig:LSACaseShapes}b), and the interface coils into its waves ($t=82.5$ in figure~\ref{fig:VortexLifeCoil}).

As the modes grow exponentially, so do $\langle P\rangle$ and $\langle\mathrm{TKE}\rangle$, which are quadratic in the mode amplitude and thus grow at $2\sigma_i$.
How soon the modes reach a finite amplitude depends on their growth rates.
In case R the ridge mode grows at $\sigma_i=0.084$, closely followed by the coil mode $(2,6)$, at 0.075 (figure~\ref{fig:LSACaseShapes}a,d), and in case C the coil mode leads clearly, at 0.110 against 0.083 for the ridge mode $(9,3)$ (figure~\ref{fig:LSACaseShapes}b,e).
Case S has the fastest growth of the three, 0.197 for its ridge mode, closely followed by the core mode $(3,2)$, at 0.193 (figure~\ref{fig:LSACaseShapes}c,f).
Since all cases start from the same seeded perturbation, $\langle P\rangle$ rises first in case S, from $t\approx60$, then in case C, from $t\approx82.5$, and last in case R, from $t\approx125$ (first frames of figures~\ref{fig:VortexLifeRidge}--\ref{fig:VortexLifeStable}).

The nonlinear stage begins as those strands and waves roll up, and $\langle P\rangle$ saturates at $t\approx165$ in case R, $t\approx120$ in case C and $t\approx80$ in case S.
In cases R and S, structures of the opposite sign ($\omega_z>0$, red) appear only around this peak ($t\approx165$ in figure~\ref{fig:VortexLifeRidge} and $t\approx80$ in figure~\ref{fig:VortexLifeStable}), so their early turbulence is fed by structures aligned with the base vortex.

Later in the nonlinear stage, however, case S departs from cases R and C: its interface stays intact, whereas theirs deform and break down.
In cases R and C, gas is expelled from the deformed interfaces: the peak of $\d\chi/\d t$ coincides with that of $-\langle\Pi\rangle$, as expected of work done against the low-pressure core, and $\chi$ peaks at about 0.14 in case R and 0.54 in case C.
Case C expels its gas closer to the peak of the production: $-\langle\Pi\rangle$ rises with $\langle P\rangle$ and peaks 17 time units after it, while $\langle P\rangle$ is still at 84\% of its peak; in case R, it peaks 30 time units after $\langle P\rangle$, together with $\langle\mathrm{TKE}\rangle$, when $\langle P\rangle$ has already fallen to about half.

The position of the leading mode's peak relative to the interface sets how much gas cases R and C expel.
Case C expels four times as much gas as case R, although the same swirl number, $q=-0.15$, gives both the same centrifugal acceleration $u_\theta^2/r$.
The coil mode moves the interface itself: at the interface its radial velocity is 50--60\% of the mode's peak velocity (figure~\ref{fig:LSACaseShapes}b), so as the mode saturates it carries the gas outward, and the energy it draws from the mean flow goes into expelling gas while that supply is largest.
The ridge mode lives in the surrounding fluid, with a radial velocity at the interface below a tenth of its peak velocity (figure~\ref{fig:LSACaseShapes}a), so it treats the interface almost as a wall.
Its energy goes into the strands, and gas is expelled only once the vortex structures reach the interface, after the production has peaked.
% The same holds across the matrix of \S\ref{sec:interface}: in the 36 two-phase cases with swirl, $-\langle\Pi\rangle$ peaks a median of 7 time units after $\langle P\rangle$ where a coil mode leads, and 18 where a ridge mode leads.

The core recaptures far more of the expelled gas in case R than in case C as the turbulence decays: by $t=850$, the dispersed share $\ced/\cpk$ remains about a third in case R but about 70\% in case C.
Case R recaptures in a burst (figure~\ref{fig:VortexLifeRidge}): $\langle\Pi\rangle$ is positive over $t\approx240$--300, and $\chi$ falls fastest at $t\approx295$, shortly after its peak.
The recapture then slows down, and $\langle\Pi\rangle$ and $\d\chi/\d t$ oscillate together about zero.
Case C has no such burst (figure~\ref{fig:VortexLifeCoil}): $\langle\Pi\rangle$ stays negative until $t\approx300$ and near zero afterwards, and $\chi$ keeps rising until $t\approx307.5$ and then falls only slowly.
Section~\ref{sec:interface} examines both the expulsion and the recapture.

On the other hand, case S does not break down despite the fastest growth and the strongest turbulence of the three cases.
Its $\langle\mathrm{TKE}\rangle$ peaks at $2.9\times10^{-2}$ (figure~\ref{fig:VortexLifeStable}), yet the interface hardly moves, and $\chi$ stays near zero.
There are two reasons.
First, neither leading mode moves the interface much: the ridge mode lives outside it, as in case R, and the core mode vanishes at it.
Second, the interface is a free surface under the centrifugal acceleration $u_\theta^2/r$, which is $(0.4/0.15)^2\approx7$ times stronger than in cases R and C.
In the stability analysis, the interface displacement balances the pressure perturbation against this centrifugal acceleration, $\zeta\approx\delta p/(\Delta\rho\,u_\theta^2/r)$, so the same pressure perturbation displaces the interface seven times less.
The turbulence that follows is then too weak to expel gas, which \S\ref{sec:ExpModel} quantifies.

\subsection{Hairpin vortices at the crossings of two modes}\label{sec:hairpin}

\begin{figure}
    \centering
    \includegraphics[width=\linewidth]{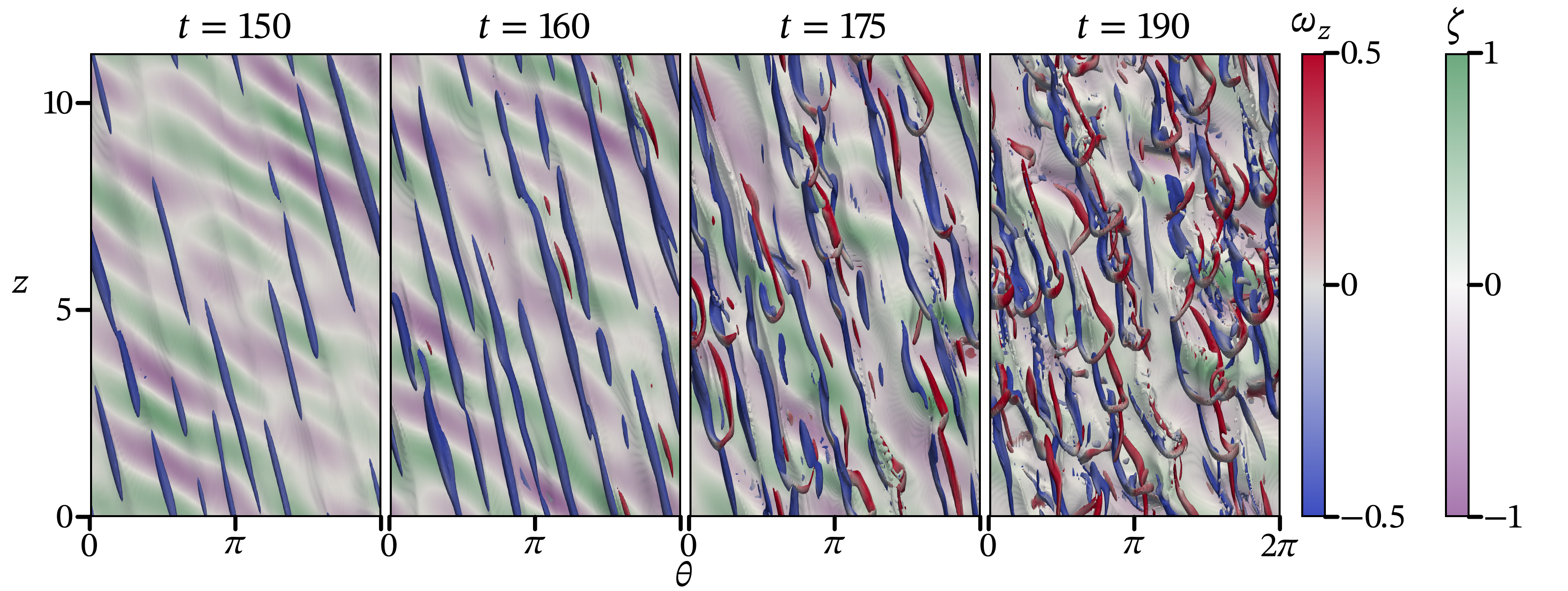}
    \caption{Hairpin formation in case R, on the interface unrolled into $(\theta,z)$: the interface coloured by the displacement $\zeta$ of the coil family (normalised), and the vortex tubes coloured by $\omega_z$. Ridge strands ($t=150$), the first counter-rotating legs (160), legs beside the strands (175) and hairpins (190).}
    \label{fig:RandomHaipinForm}
\end{figure}

\begin{figure}
    \centering
    \includegraphics[width=\linewidth]{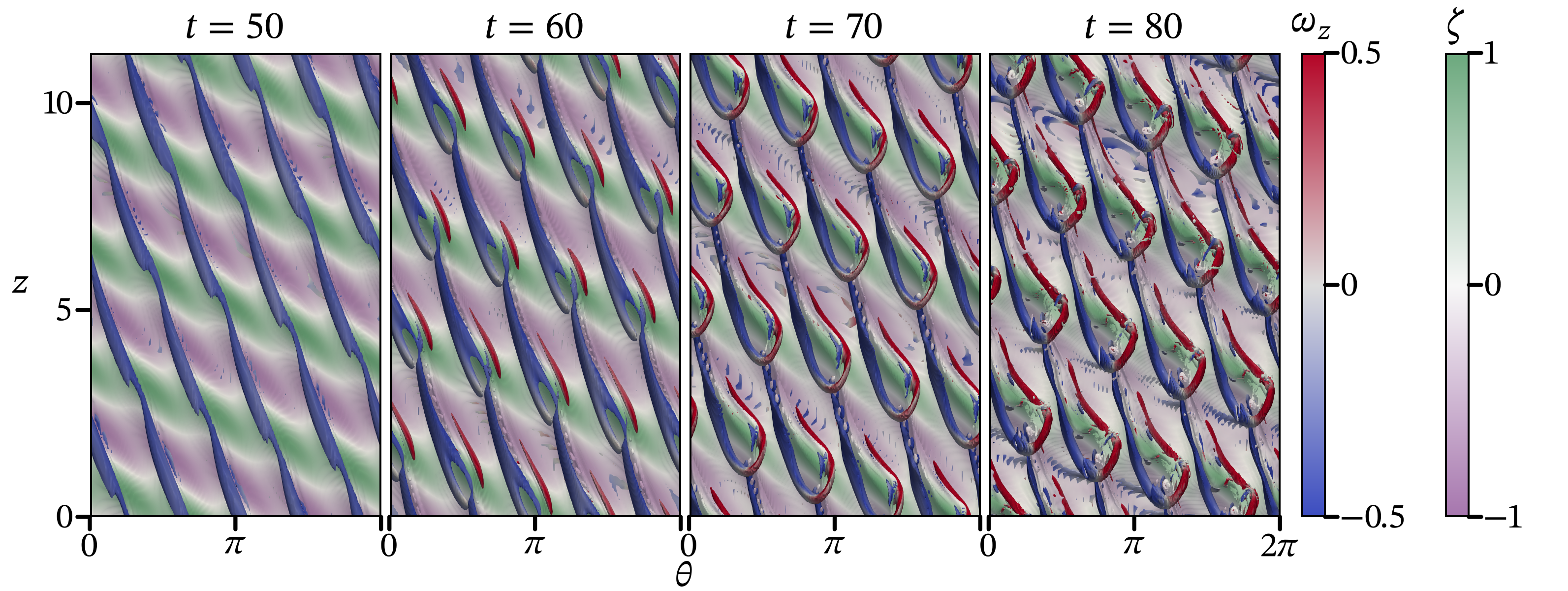}
    \caption{As figure~\ref{fig:RandomHaipinForm}, for a simulation seeded with only the ridge mode $(5,3)$ and the coil mode $(1,4)$, at $t=50$--80: one hairpin forms at each of the $|m_{\theta,1}m_{z,2}-m_{\theta,2}m_{z,1}|=17$ crossings of the two wave systems.}
    \label{fig:SeededHaipinForm}
\end{figure}

\begin{figure}
    \centering
    \includegraphics[width=\linewidth]{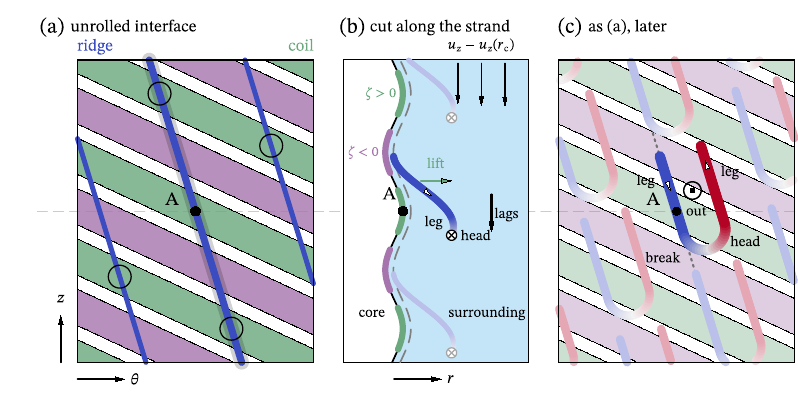}
    \caption{Formation of a hairpin at a crossing.
    (a) The unrolled interface: ridge strands (blue) cross the coil crests (green) and troughs (purple); circles mark the crossings.
    (b) A cut along the strands through crossing A: the coil crest lifts the strand into slower jet fluid (arrows, $u_z-u_z(\rc)$), so the lifted part lags to $-z$ and becomes the head. Note the inertial reference frame moving with the core, thus seeing an adverse velocity field.
    (c) Later: the strand breaks on its $-z$ side, a counter-rotating leg (red) forms beside it, and fluid is ejected outward between the legs.}
    \label{fig:HaipinMechanism}
\end{figure}

Case R produces hairpin vortices from $t\approx185$ (figure~\ref{fig:VortexLifeRidge}).
Unrolling the interface shows where they come from (figure~\ref{fig:RandomHaipinForm}).
The ridge strands ($\omega_z<0$) lie along the ridge crests, and the weaker coil waves cross them at about $60^\circ$.
Counter-rotating legs ($\omega_z>0$) appear from $t\approx160$ and join the strands into hairpins by $t\approx190$, where the coil waves are strongest.

The crossings of the ridge and coil modes produce the hairpin vortices.
A simulation seeded with only the ridge mode $(m_{\theta,1},m_{z,1})=(5,3)$ and the coil mode $(m_{\theta,2},m_{z,2})=(1,4)$ forms one hairpin at each crossing of the two wave systems (figure~\ref{fig:SeededHaipinForm}).
On the periodic interface the two wave systems cross $|m_{\theta,1}m_{z,2}-m_{\theta,2}m_{z,1}|$ times, here 17, and exactly 17 hairpins form in this carefully seeded case.

The axial shear of the jet turns each crossing into a hairpin (figure~\ref{fig:HaipinMechanism}).
At the crossing, the coil crest lifts the ridge strand outward (figure~\ref{fig:HaipinMechanism}a,b).
The lifted part enters slower jet fluid and lags to $-z$, where it becomes the head, drawing azimuthal vorticity from the axial shear.
The strand then breaks on its $-z$ side, and connects to a counter-rotating leg beside it, between neighbouring strands (figure~\ref{fig:HaipinMechanism}c).
Fluid ejected outward between the legs further breaks the interface (figure~\ref{fig:HaipinMechanism}c).
The crossings travel along the axis with the fluid in which the legs form, so the legs move with the crossing, whereas the heads, in slower fluid, fall behind it.

The mechanism needs the strands to form while the coil waves are still finite, so the ridge and coil modes must grow at similar rates, as they do in case R (0.084 and 0.075).
In case R the coil family leads from the seeded perturbation until $t\approx107$, when the two families reach equal amplitude; the ridge family then takes over and forms the strands under the coil waves.
In case C the coil mode grows so much faster that it breaks the interface before any strands form; its later hairpin-like loops ($t=197.5$ in figure~\ref{fig:VortexLifeCoil}) come from the roll-up of the coil waves, similar to \citet{duraisamyEvolutionIsolatedTurbulent2008}, and are not ordered.

These hairpins differ from those of wall turbulence, which form over randomly placed streaks and regenerate in packets \citep{zhouMechanismsGeneratingCoherent1999,adrianHairpinVortexOrganization2007}.
Here, the hairpins form in a lattice set by two modes and do not regenerate.
A channel flow over a moving, inclined wavy wall should produce a similar staggered lattice, with the wall waves in place of the coil waves and the near-wall streaks in place of the strands.

\section{Gas expulsion and recapture}\label{sec:interface}

This section examines the expulsion and recapture phases of the breakdown documented above.
The low-pressure core acts as a potential well, which holds the gas in the core and draws expelled gas back into it.
The depth of the well is set by a single dimensionless group, the centrifugal Richardson number $\Ri$ (\S\ref{sec:ExpModel}).
Weighing the well depth against the energy that launches the gas gives a turbulent Froude number $\Fr$, which we use in \S\ref{sec:kick} to model the peak expelled fraction.
Section~\ref{sec:test} tests both dimensionless groups against all 49 cases.

\subsection{The centrifugal potential well and its Richardson number} \label{sec:ExpModel}

\begin{figure}
    \centering
    \includegraphics{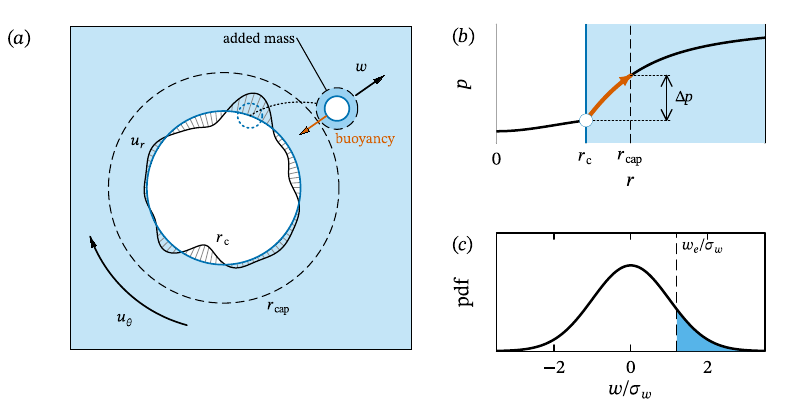}
    \caption{Schematic model of gas expulsion: (a) Radial dynamic balance on a gas parcel,
    (b) the potential well, a rise $\Delta p$ of the base pressure from $\rc$ to $r_\mathrm{cap}$, and (c) Gaussian distribution of the launch velocity $w$, with standard deviation $\sigma_w$.}
    \label{fig:PotentialWell}
\end{figure}

The well sets how fast a gas parcel must leave the interface to escape the core.
A parcel leaves the interface with a radial launch velocity, while centrifugal buoyancy pulls it back against its inertia and added mass (figure~\ref{fig:PotentialWell}a).
Its radial velocity $w$ then obeys
\begin{align}\label{eq:parcel}
    \frac{\d w}{\d t} = -\Atw_\mathrm{m}\,\frac{u_\theta^2}{r}, \qquad
    \Atw_\mathrm{m} = \frac{1-\lrho}{\lrho + C_\mathrm{m}},
\end{align}
where the modified Atwood number $\Atw_\mathrm{m}$ accounts for the added mass through the coefficient $C_\mathrm{m}=\tfrac12$ of a sphere; $C_\mathrm{m}=1$ would recover the classical Atwood number $(1-\lrho)/(1+\lrho)$.
The parcel counts as expelled once it reaches $r_\mathrm{cap}$ (\S\ref{sec:chi}).
Between $\rc$ and $r_\mathrm{cap}$, the swirl of the frozen base flow raises the pressure by
\begin{align}
    \Delta p = \rhos\int_{\rc}^{r_\mathrm{cap}}\frac{u_\theta^2}{r}\dd{r} = \tfrac12\rhos q^2 I,
    \qquad I = \int_{\rc}^{r_\mathrm{cap}}2\frac{(1-\e^{-r^2})^2}{r^3}\dd{r} = 0.206,
\end{align}
which forms the well (figure~\ref{fig:PotentialWell}b).
The well integral $I$ depends only on the vortex profile; it stops at $r_\mathrm{cap}$ because $\chi$ counts gas beyond it as expelled even if the gas later falls back.
Writing $\d w/\d t=w\,\d w/\d r$ and integrating (\ref{eq:parcel}) from $\rc$ to $r_\mathrm{cap}$ gives the escape velocity $w_e$, the smallest launch velocity that reaches $r_\mathrm{cap}$,
\begin{align}
    w_e^2 = q^2\Atw_\mathrm{m}\,I.
\end{align}
The depth of the well, as felt by the gas, is therefore set by a single dimensionless group, the centrifugal Richardson number
\begin{align}
    w_e^2\sim\Ri = q^2\Atw_\mathrm{m} = \frac{q^2(1-\lrho)}{\lrho+\tfrac12},
\end{align}
which compares the centrifugal restoring energy of the gas with the squared velocity scale, $U^2=1$.
For the cases R, C and S, $\Ri=0.044$, $0.034$ and $0.31$.

\subsection{Expulsion model: launch and escape velocities}\label{sec:kick}

% \begin{figure}
%     \centering
%     \includegraphics{gfx/MultiqVortex3DRandomN512SymDRoM_qRhoMatrix_Re10000_Koren_Peel_t900TKEJet.pdf}
%     \caption{Peak $\langle\mathrm{TKE}\rangle$ ($t\le400$) against the kinetic energy of the initial axial flow, $E_\mathrm{shear}$, for the 49 cases, coloured by $q$; the cases R, C and S are marked.}
%     \label{fig:TKEJet}
% \end{figure}

The turbulence sets the launch velocities of the gas parcels.
It draws its energy from the axial shear, not from the swirl, which is centrifugally stable \citep{rayleighDynamicsRevolvingFluids1917}.
We take the launch velocities to be Gaussian, with a variance that follows the shear energy, the kinetic energy of the axial flow,
\begin{align} \label{eq:swejet}
    \sigma_w^2 \sim E_\mathrm{shear} = \int_0^\infty \rho u_z^2\, 2\pi r\dd{r} = 1.443\lrho + 0.127,
\end{align}
evaluated for the jet (\ref{eq:quz}) with the density of each fluid.
The ratio of the escape energy to the turbulent launch energy then defines a turbulent Froude number,
\begin{align}
    \Fr^{-2} \equiv \frac{\Ri}{E_\mathrm{shear}}\sim\left(\frac{w_\mathrm{e}}{\sigma_w}\right)^2.
\end{align}
The peak expelled fraction then scales with the share of parcels launched faster than $w_e$, $\tfrac12\erfc(w_e/\sqrt2\,\sigma_w)$ (figure~\ref{fig:PotentialWell}c).
A vortex without a well, $\Ri=0$, mixes its gas through the box to the fully mixed level $b=0.987$ of \S\ref{sec:chi}, which sets the prefactor,
\begin{align}
    \cpk = b\erfc(\Fr^*/\Fr).
\end{align}
The single constant $\Fr^*$ absorbs the constants of proportionality, including the well integral $I$ and the share of $E_\mathrm{shear}$ that goes into the launch energy.

The turbulent Froude number carries the analogy with free-surface turbulence into the vortex, with the centrifugal force in place of gravity.
Like the Froude number that \citet{yuNumericalInvestigationShearflow2019} build on the velocity deficit and depth of the initial shear flow, it rests on the base flow alone, so it can be evaluated before the breakdown.
The analogy differs in one respect: here the jet runs through both fluids, and $E_\mathrm{shear}$ sums its kinetic energy in each fluid.
At a free surface, the shear flow and its turbulence live in the water, since the air is too light to hold much kinetic energy \citep{brocchiniDynamicsStrongTurbulence2001,yuNumericalInvestigationShearflow2019}.
For $\lrho\le10^{-2}$ the surrounding fluid holds 90--99\% of $E_\mathrm{shear}$, as at an air--water interface. The situation changes for heavier cores. For example, for $\lrho\ge0.1$ the jet of the core holds more than half.

\subsection{Test against the simulations}\label{sec:test}

\begin{figure}
    \centering
    \includegraphics{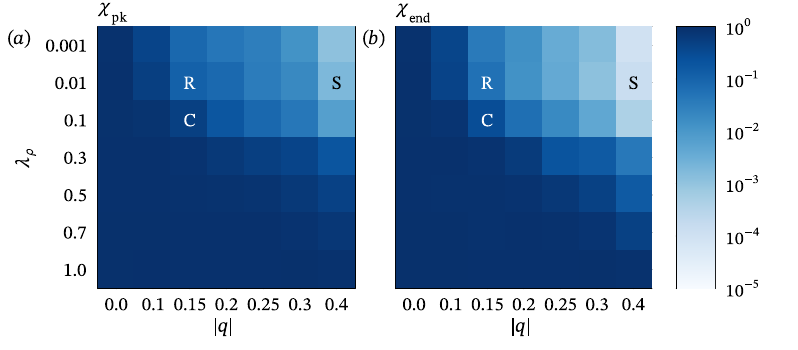}
    \caption{(a) Peak expelled fraction $\cpk$ and (b) final expelled fraction $\ced$ over the 49 cases; the cases R, C and S are marked.}
    \label{fig:PeelOffMap}
\end{figure}

\begin{figure}
    \centering
    \includegraphics{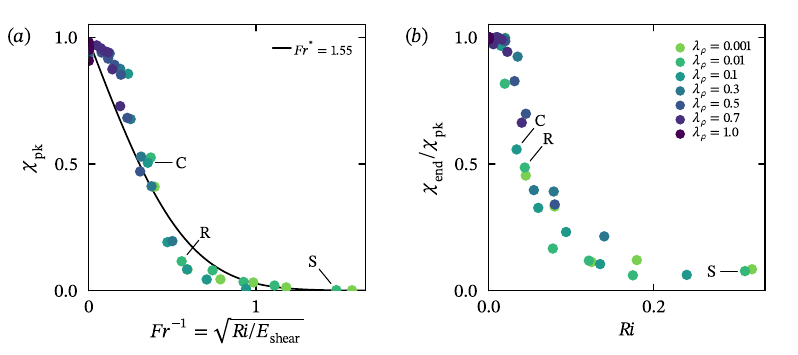}
    \caption{(a) The peak expelled fraction $\cpk$ against $\Fr^{-1}=\sqrt{\Ri/E_\mathrm{shear}}$, with the expulsion model (line, $\Fr^*=1.55$). (b) The dispersed share $\ced/\cpk$ against $\Ri$. Colours give $\lrho$; the cases R, C and S are marked.}
    \label{fig:PeelOffLine}
\end{figure}

Both the peak and the final expelled fraction fall as the swirl grows and as the core gets lighter (figure~\ref{fig:PeelOffMap}).
Heavy cores, $\lrho=0.5$ and 0.7, expel more than half of their gas at every swirl number, whereas the lightest cores, $\lrho\le10^{-2}$, expel only few thousandths at $q=-0.4$.
The final expelled fraction falls further than the peak, since part of the expelled gas is recaptured: at $q=-0.4$, the cores with $\lrho\le0.1$ recapture more than 90\% of what they expel.

The turbulent Froude number collapses the peak expelled fraction (figure~\ref{fig:PeelOffLine}a).
The expulsion model fits $\cpk$ over three decades with the single constant $\Fr^*=1.55$ ($R^2=0.94$ in both $\cpk$ and $\ln\cpk$).
The data drop more sharply than the model near $\Fr^{-1}\approx0.4$: 20 of the 21 cases with $0<\Fr^{-1}<0.4$ lie above the fit, by up to 0.26 in $\cpk$, and all eight with $0.45<\Fr^{-1}<0.8$ lie below it, by up to 0.11.
Below $\Fr^*$ ($\Fr^{-1}>0.65$) the expulsion fades smoothly, as the Gaussian tail of the launch velocities predicts: the peak expelled fraction falls from 16\% at $\Fr=\Fr^*$ to 0.5\% at $\Fr=\Fr^*/2$.
The constant $\Fr^*$ is thus the scale of a smooth decay, not a threshold like the critical Froude number below which shear-flow free-surface turbulence entrains no air \citep{yuNumericalInvestigationShearflow2019}.

The scatter about the fit follows the case's leading mode, which the model ignores.
Case C lies 16\% above the fit and case R a factor of 1.9 below, as the coil mode expels the gas while the production peaks and the ridge mode only after it (\S\ref{sec:anatomy}).
The same order holds where the two families compete, $\lrho\le0.1$ and $0.1\le|q|\le0.25$: the four coil-led cases lie 7--43\% above the fit, and seven of the eight ridge-led cases lie below it, by up to a factor of 2.3.
Both of the largest relative departures lie at the strongest swirl, $q=-0.4$: $\lrho=0.1$ lies a factor of 5.5 below the fit, and $\lrho=10^{-3}$ a factor of 2.2 above.
Both cases expel less than 1\% of their gas, however, so they differ from the fit by less than 0.04 in $\cpk$, and the model still predicts that these vortices keep their gas.

The dispersed share, in contrast, collapses on $\Ri$ rather than on $\Fr$ (figure~\ref{fig:PeelOffLine}b).
Half of the expelled gas remains dispersed at $\Ri\approx0.05$, and at most 12\% beyond $\Ri=0.17$.
The Froude number would not collapse it: %the case with $\lrho=0.3$, $q=-0.3$, and the light cores at $q=-0.1$ share $\Fr^{-2}\approx0.14$--0.16, but the first keeps 40\% of its expelled gas and the others 82--96\%, in line with their vastly different $\Ri$ of 0.079 and 0.02.
once the turbulence has passed its peak, the energy that expelled the gas no longer matters, and the well alone recaptures it against the decaying turbulence.
The dispersed share is then the part of the expelled gas that the breakdown throws beyond the reach of the well, a share that shrinks as the well deepens.

The recapture is the counterpart of degassing under a free surface, where buoyant rise competes with turbulent advection \citep{gayloEffectDegassingBubble2024}.
The well, though, differs from gravity in its reach.
Outside the core the swirl falls as $1/r$ and its pull as $1/r^3$, so gas thrown a few radii from the column feels little of it, whereas gravity pulls entrained air back to a free surface from any depth.

\section{Conclusion}\label{sec:conclude}

This work considers the breakdown of a columnar light-core $q$-vortex at $\Rey=10^4$ over 49 combinations of density ratio, $10^{-3}\le\lrho\le1$, and swirl number, $-0.4\le q\le0$, studied with iLES simulations and viscous linear stability analysis, and quantified using axially Favre-averaged energy budgets and the expelled fraction of gas.
The light core turns the swirl into a centrifugal potential well, which selects the instability that breaks the column down and decides the fate of the gas.
Its depth is measured by a centrifugal Richardson number, $\Ri=q^2\Atw_\mathrm{m}$.

The breakdown starts from the linear modes that the stability analysis predicts.
When $\Ri$ is small, the leading mode is a coil mode, which the density jump creates and which displaces the interface itself; at larger $\Ri$ a helical ridge mode, which lives in the surrounding fluid just outside the interface, takes over in light cores.
The radial location of the leading mode's peak relative to the interface determines how rapidly it expels the gas.
The coil mode carries the interface outward as it grows, so it expels gas while the shear still feeds the turbulence near its peak rate, whereas the ridge mode treats the interface almost as a wall and expels gas only through the later turbulence, after that supply has peaked.
At the largest $\Ri$, the surrounding fluid transitions to turbulence the earliest and hardest, yet the interface, a free surface under a stronger centrifugal acceleration, keeps its integrity.

Where the coil and ridge modes grow at similar rates, they also order the coherent turbulent structures.
The coil's interface wave crests lift the vortex strands of the ridge mode into slower jet fluid, where the lifted part lags behind and becomes the head of a hairpin vortex, so one hairpin forms at each crossing of the two wave systems; a simulation seeded with only one ridge mode and one coil mode forms exactly one hairpin at each of their crossings.
Unlike the hairpins of wall turbulence, which grow over random streaks and regenerate in packets, these form in a lattice set by the two modes and do not regenerate.

Once the column has broken down, the depth of the well also sets how much gas leaves and how much of it returns.
Expulsion is based on the competition of the well and the turbulence, which draws its energy from the shear energy of the axial flow, $E_\mathrm{shear}$.
A turbulent Froude number, $\Fr=\sqrt{E_\mathrm{shear}/\Ri}$, measures this competition and predicts the peak expelled fraction over three decades with a single constant, $\Fr^*=1.55$ ($R^2=0.94$).
Coil-led cases expel more gas than predicted and ridge-led cases mostly less, since, as mentioned above, the coil mode expels gas while the shear still feeds the turbulence near its peak rate and the ridge mode only after.
Recapture, in contrast, depends on $\Ri$ alone: half of the expelled gas stays dispersed at $\Ri\approx0.05$, and at most 12\% beyond $\Ri=0.17$.
Expulsion and recapture thus mirror air entrainment and degassing at a turbulent free surface \citep{yuNumericalInvestigationShearflow2019,gayloEffectDegassingBubble2024}, with the well in place of gravity, but $\Fr^*$ marks a smooth decay rather than the threshold below which a free surface entrains no air.

These results give the swirl that a light-core vortex needs to keep its gas.
An air or vapour core has $\Fr^{-2}\approx16q^2$, so its peak expelled fraction exceeds a few per cent only for $|q|\lesssim0.25$.
Extrapolated beyond the simulated swirl to a trailing tip vortex, whose swirl number is typically of order one, the model gives $\Fr=\mathcal{O}(0.1)$, far below $\Fr^*$, so its cavity should survive the turbulence from the surrounding fluid, like the case of strong swirl $q=-0.4$.
An intact cavity, however, is no sign of a calm vortex: the ridge mode and the turbulence it feeds live in the liquid and barely move the interface, so the noise it may radiate can go unseen in images of the cavity.

Since $\Fr$ and $\Ri$ follow from the base flow alone, they predict how much gas a light-core vortex expels and how much of it returns without resolving the breakdown, which makes them a natural subgrid closure for gas transport by unresolved vortices in ship wakes, under breaking waves and behind cavitating propellers.
The expulsion model depends on the vortex profile only through $E_\mathrm{shear}$ and the integral $I$ of the centrifugal acceleration across the well, which $\Fr^*$ absorbs here.
It can thus extend to other cavity profiles \citep{bosschersAnalyticalSemiempiricalModel2018,xuSwirlingInstabilityViscous2024}, and so to the vortices of each of these flows.

\begin{bmhead}[Declaration of AI Use.] During the preparation of this work, the authors used Claude Opus 5.5 and Gemini 3.5/4.0 to help develop analysis and plotting scripts, and to improve the readability of the manuscript. The authors independently verified all generated or modified output, including equations and numerical results, and take full responsibility for the accuracy and integrity of the published work. \end{bmhead}

\begin{bmhead}[Declaration of interests.] The authors report no conflict of interest. \end{bmhead}

% to developp

\appendix
\renewcommand\theHsection{\Alph{section}} % hyperref anchors distinct from §1--3

% metric of surface tension (pseudo surface tension term) and not related during breakdown

\section{Axially Favre-averaged energy budgets} \label{appen:Favre}

The column is homogeneous along its axis, so we average over $z$,
\begin{align}
    \overline{\phi}(x,y,t) = \frac{1}{L_z}\int_0^{L_z}\phi(x,y,z,t) \dd{z}, \label{eq:ReynoldsAvg}
\end{align}
with $\phi'=\phi-\overline{\phi}$.
As the density varies, we split the velocity about its density-weighted (Favre) average, which preserves the momentum,
\begin{align}
    \widetilde{\phi} = \frac{\overline{\rho\phi}}{\overline{\rho}}, \qquad \phi''=\phi-\widetilde{\phi},
\end{align}
so that $\overline{\rho\phi''}=0$; in particular, the velocity fluctuations carry no net momentum.
The kinetic energy then splits exactly into a mean and a turbulent part, without the cross term that the plain average leaves,
\begin{align*}
    \tfrac12\overline{\rho u_i u_i}
    = \underbrace{\tfrac12\overline{\rho}\, \widetilde{u}_i \widetilde{u}_i}_{\mathrm{MKE}}
    + \underbrace{\tfrac12\overline{\rho}\,\widetilde{u_i'' u_i''}}_{\mathrm{TKE}}.
\end{align*}
The two means differ by the turbulent mass flux, $\overline{u_i}-\widetilde{u}_i=\overline{u_i''}=-\overline{\rho'u_i'}/\overline{\rho}$, which vanishes at uniform density.

The average removes every $z$-derivative, so only $\beta\in\{x,y\}$ remains in the divergences.
Mass conservation and incompressibility become
\begin{align}
    \partial_t\overline{\rho}+\partial_\beta(\overline{\rho}\,\widetilde{u}_\beta)=0, \qquad \partial_\beta\overline{u}_\beta=0,
\end{align}
so the Favre mean velocity is not solenoidal,
\begin{align}
    \partial_\beta\widetilde{u}_\beta = -\partial_\beta\overline{u_\beta''} = -\frac{1}{\overline{\rho}}\frac{\overline{\mathrm{D}}\,\overline{\rho}}{\overline{\mathrm{D}}t},
    \qquad \frac{\overline{\mathrm{D}}}{\overline{\mathrm{D}}t}=\partial_t+\widetilde{u}_\beta\partial_\beta :
    \label{eq:meandil}
\end{align}
the Favre mean flow dilates where the turbulent mass flux brings gas in and lowers the averaged density, and contracts where it brings surrounding fluid in.
With $\mu$ including the factor $1/\Rey$, and $\partial_z\overline{p}=0$ in the periodic column, the averaged momentum equation is
\begin{align}
    \partial_t(\overline{\rho}\,\widetilde{u}_i)+\partial_\beta\left(\overline{\rho}\,\widetilde{u}_\beta\widetilde{u}_i+\overline{\rho}\,\widetilde{u_i''u_\beta''}\right)
    = -\partial_i\overline{p}+\partial_\beta\left(2\overline{\mu S_{i\beta}}\right),
\end{align}
where $S_{i\beta}=(\partial_iu_\beta+\partial_\beta u_i)/2$ is the strain rate.
Its product with $\widetilde{u}_i$ gives the budget of the MKE, and subtracting that from the average of the equation for $\tfrac12\rho u_iu_i$ gives the budget of the TKE,
\begin{align}
    \partial_t\mathrm{MKE} + \partial_\beta T^m_\beta
    &= -P - \Pi - \mathcal{C} - \overline{\rho}\varepsilon_m,
    \label{eq:MKEa} \\
    \partial_t\mathrm{TKE} + \partial_\beta T_\beta
    &= P + \Pi - \mathcal{C} - \overline{\rho}\varepsilon,
    \label{eq:TKEa}
\end{align}
with the sources
\begin{align*}
    P &= -\overline{\rho}\,\widetilde{u_i''u_\beta''}\,\partial_\beta \widetilde{u}_i, &
    \Pi &= -\overline{u_\beta''}\,\partial_\beta \overline{p}, &
    \mathcal{C} &= 2\widetilde{S}_{ij}\,\overline{\mu S''_{ij}}, \\
    \overline{\rho}\varepsilon_m &= 2\overline{\mu}\,\widetilde{S}_{ij}\widetilde{S}_{ij}, &
    \overline{\rho}\varepsilon &= 2\overline{\mu S''_{ij}S''_{ij}},
\end{align*}
where $\widetilde{S}_{ij} = (\partial_i \widetilde{u}_j + \partial_j \widetilde{u}_i)/2$ and $S''_{ij} = (\partial_i u''_j + \partial_j u''_i)/2$, so that $S_{ij}=\widetilde{S}_{ij}+S''_{ij}$, and with the fluxes $T^m_\beta$ and $T_\beta$.
% \begin{align*}
%     T^m_\beta &= \widetilde{u}_\beta\,\mathrm{MKE} + \overline{p}\,\overline{u}_\beta + \overline{\rho}\,\widetilde{u}_i\,\widetilde{u_i''u_\beta''} - 2\widetilde{u}_i\,\overline{\mu S_{i\beta}}, \\
%     T_\beta &= \widetilde{u}_\beta\,\mathrm{TKE} + \tfrac12\overline{\rho u_i''u_i''u_\beta''} + \overline{p'u_\beta'} - 2\overline{\mu S''_{i\beta}u_i''} - 2\widetilde{S}_{i\beta}\,\overline{\mu u_i''}.
% \end{align*}

The fluxes only redistribute energy across the section and integrate to zero over the periodic cross-section, so the sources alone set the integrated budgets of \S\ref{sec:favre}.

The production $P$ and the pressure work $\Pi$ appear with opposite signs in (\ref{eq:MKEa}) and (\ref{eq:TKEa}), so both are exact transfers between the mean flow and the turbulence.
$P$ is the work of the Reynolds stress against the mean strain, fed by the radial shear of both the axial jet ($i=3$) and the swirl ($i\in\{1,2\}$).
$\Pi$ is the work of the mean pressure gradient on the turbulent mass flux, $\Pi=\overline{\rho'u_\beta'}\,\partial_\beta\overline{p}/\overline{\rho}$, the centrifugal buoyancy flux of \S\ref{sec:favre}; it has no single-phase counterpart and vanishes at matched density.
Since $\partial_\beta\overline{u}_\beta=0$, $\Pi$ differs from the pressure--dilatation $-\overline{p}\,\partial_\beta\widetilde{u}_\beta$ only by a divergence, so that by (\ref{eq:meandil})
\begin{align}
    \langle\Pi\rangle = \left\langle\frac{\overline{p}}{\overline{\rho}}\,\frac{\overline{\mathrm{D}}\,\overline{\rho}}{\overline{\mathrm{D}}t}\right\rangle :
\end{align}
the exchange is driven by the radial redistribution of the phases.
We use $\Pi$ rather than the pressure--dilatation formulation because it contains only $\partial_\beta\overline{p}$, and so, unlike the latter, does not depend locally on the pressure level, which is arbitrary in incompressible flow.

The viscous terms are not transfers.
The dissipations $\overline{\rho}\varepsilon_m$ and $\overline{\rho}\varepsilon$ are non-negative, whereas the cross-dissipation $\mathcal{C}$, the correlation of viscosity and fluctuating strain working against the mean strain, can take either sign and enters both budgets with the same sign; it vanishes when $\mu$ and $\rho$ are both uniform.
Only the total viscous loss is constrained,
\begin{align}
    \left(\overline{\rho}\varepsilon_m + \mathcal{C}\right) + \left(\overline{\rho}\varepsilon + \mathcal{C}\right) = 2\overline{\mu S_{ij}S_{ij}} \geq 0 ,
    \label{eq:totdiss}
\end{align}
so $\mathcal{C}$ shares this loss between the two budgets rather than producing turbulence.

In the iLES, the scheme \textit{per se} also removes kinetic energy.
We measure this numerical dissipation as the residual of the integrated budget,
\begin{align}
    \overline{\rho}\varepsilon_\mathrm{num}=-\frac{\d}{\d t}\langle\mathrm{MKE}+\mathrm{TKE}\rangle-\langle2\overline{\mu S_{ij}S_{ij}}\rangle,
    \label{eq:epsnum}
\end{align}
which Appendix~\ref{appen:Grid} uses to judge the resolution.
% All terms are evaluated at every time step on the staggered grid of the solver; as a check, $\langle\mathrm{MKE}\rangle+\langle\mathrm{TKE}\rangle$ equals the kinetic energy of the three-dimensional field per unit length, $L_z^{-1}\int\tfrac12\rho u_iu_i\dd{V}$, to single-precision round-off.

\section{Grid convergence} \label{appen:Grid}

\begin{figure}
    \centering
    \includegraphics[width=\linewidth]{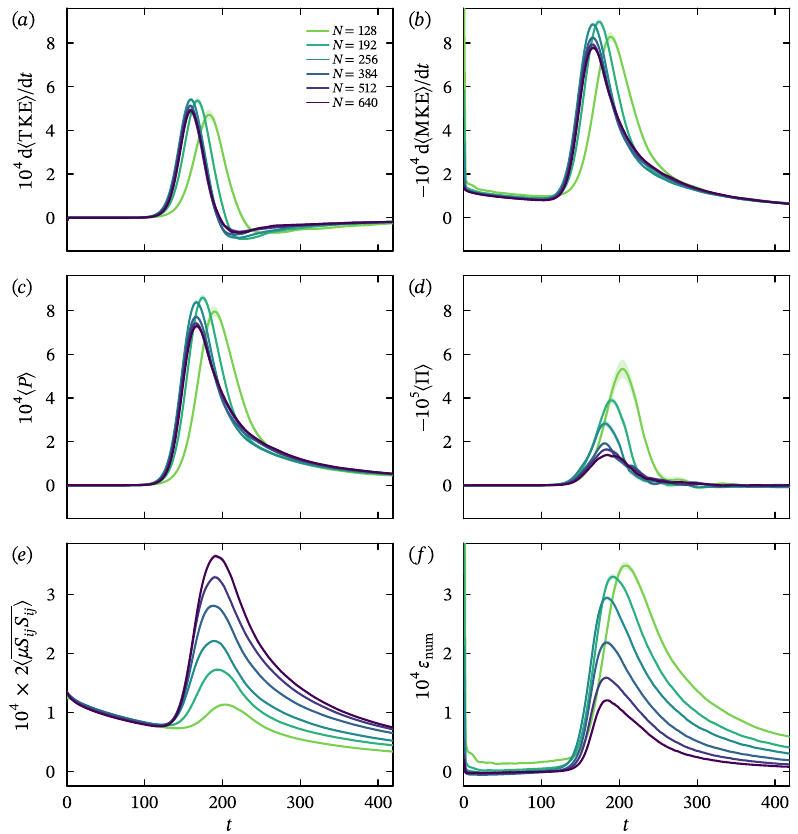}
    \caption{Ensemble-averaged energy budget of case R at $N=128$ to 640 (20 realizations each; bands give the standard error between realizations): (a) $\d\langle\mathrm{TKE}\rangle/\d t$ and (b) $-\d\langle\mathrm{MKE}\rangle/\d t$, (c) the production $\langle P\rangle$, (d) the pressure work $-\langle\Pi\rangle$, (e) the physical dissipation $\langle2\overline{\mu S_{ij}S_{ij}}\rangle$ and (f) the numerical dissipation $\overline{\rho}\varepsilon_\mathrm{num}$.}
    \label{fig:FavreBudgetConvergence}
\end{figure}

\begin{figure}
    \centering
    \includegraphics{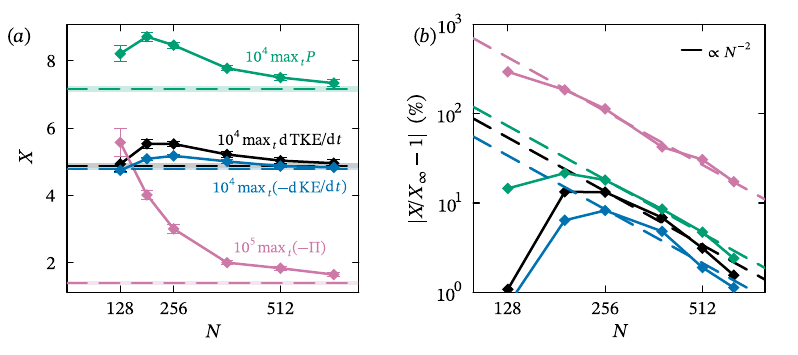}
    \caption{(a) Peaks of $X$ of the ensemble-averaged $\d\langle\mathrm{TKE}\rangle/\d t$, $\langle P\rangle$, $-\langle\Pi\rangle$ and $-\d\langle\mathrm{KE}\rangle/\d t$, with $\mathrm{KE}=\mathrm{MKE}+\mathrm{TKE}$, against $N$, with their grid-converged limits (dashed) from fitting over $N\ge256$. (b) The relative error, against the fitted $CN^{-2}$ (dashed).}
    \label{fig:BudjetPeakConvergence}
\end{figure}

\begin{figure}
    \centering
    \includegraphics{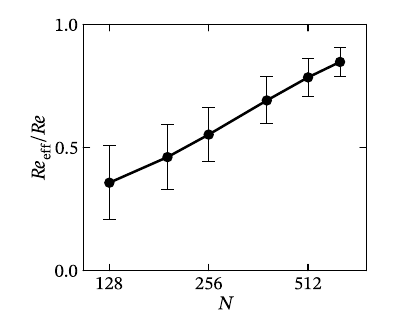}
    \caption{Effective Reynolds number after breakdown against $N$: the mean over $t=120$--420 of the ensemble-averaged $\Rey_\mathrm{eff}/\Rey$, with its standard deviation in time.}
    \label{fig:HistRe}
\end{figure}

The breakdown of a single vortex is chaotic, depending on the seeded perturbation which differs between grids.
We therefore compare ensembles rather than single simulations, with 20 realizations of case R at each of $N=128$, 192, 256, 384, 512 and 640, each simulated until $t=420$.

The ensemble-averaged budgets converge (figure~\ref{fig:FavreBudgetConvergence}).
$\langle P\rangle$, its timing and the rates of change of $\langle\mathrm{MKE}\rangle$ and $\langle\mathrm{TKE}\rangle$ collapse from $N=384$, while the physical dissipation grows and the numerical dissipation falls with $N$ as the dissipation is transferred from the iLES scheme to the resolved viscous force.
A second-order Richardson extrapolation, $X=X_\infty+CN^{-2}$ fitted to each peak $X$ over $N\ge256$, gives its grid-converged limit $X_\infty$ (figure~\ref{fig:BudjetPeakConvergence}).
At $N=512$ the peak of $\langle P\rangle$ is within $4.7\%$ of its limit, the peak of $\d\langle\mathrm{TKE}\rangle/\d t$ within $3.1\%$; their changes shrink with each refinement, as second-order convergence requires.
The peak loss rate of the total kinetic energy, $-\d\langle\mathrm{KE}\rangle/\d t$, is within 2\%, although its split between physical and numerical dissipation still shifts with $N$ (figure~\ref{fig:FavreBudgetConvergence}e,f).
$\langle \Pi \rangle$ also converges (figure~\ref{fig:BudjetPeakConvergence}b), but its relative error is larger, about 25\% at $N=512$, only because its peak is about 50 times smaller than that of $\langle P\rangle$; in absolute terms its error is about a tenth of that of $\langle P\rangle$. 
The energy budget thus still converges without surface tension.
% Unlike the production, it rests on the sharp density field, which has no smallest scale, as surface tension is neglected.
% No capillary scale stops the breakup of the gas, and without diffusion nothing smooths the density jump, so at every $N$ the interface keeps folding and breaking up down to the grid, as the grid-scale bubbles in figures~\ref{fig:VortexLifeRidge} and \ref{fig:VortexLifeCoil} show.
% The share of the mass flux carried at the grid scale thus changes with each refinement: the grid chases a smallest bubble that the continuum problem does not have.
% A finite Weber number would set a smallest bubble, and $\langle\Pi\rangle$ would then converge faster once the grid resolves it.

The numerical dissipation is the subgrid model of the iLES, so it should not vanish but stay below the physical dissipation.
We measure it by the effective Reynolds number, at which the physical dissipation alone would remove all the energy that is lost,
\begin{align}
    \frac{\Rey_\mathrm{eff}}{\Rey} = \frac{\langle2\overline{\mu S_{ij}S_{ij}}\rangle}{\langle2\overline{\mu S_{ij}S_{ij}}\rangle+\overline{\rho}\varepsilon_\mathrm{num}},
\end{align}
with $\overline{\rho}\varepsilon_\mathrm{num}$ from (\ref{eq:epsnum}), evaluated from the ensemble means at each time.
Before breakdown, over $t=5$--100, $\Rey_\mathrm{eff}/\Rey$ is within 5\% of 1 at $N\ge256$: the scheme removes no measurable energy from the laminar column, and the linear stage is resolved.
After breakdown, the numerical share of the dissipation falls as the grid is refined, and $\Rey_\mathrm{eff}$ rises towards $\Rey=10^4$ (figure~\ref{fig:HistRe}). %, but not as $N^{-2}$ (figure~\ref{fig:HistRe}): the mean of $\Rey_\mathrm{eff}/\Rey$ over $t=120$--420 is 0.69, 0.79 and 0.85 at $N=384$, 512 and 640.
At $N=512$ the iLES scheme removes only about a fifth of the energy dissipated.

\section{Linear stability analysis} \label{appen:LSA}

\begin{figure}
    \centering
    \includegraphics{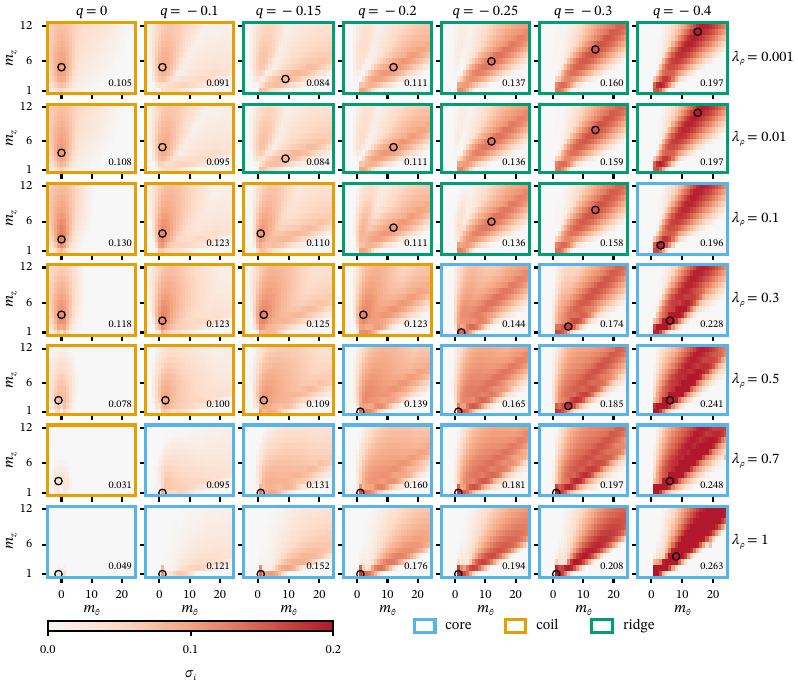}
    \caption{Growth rate $\sigma_i$ of the modes $(m_\theta,m_z)$ over the matrix of density ratios and swirl numbers. The circle marks the fastest mode, with its $\sigma_i$, and the frame colour gives its leading family: core (blue), coil (orange) or ridge (green).}
    \label{fig:LSARM}
\end{figure}

\begin{figure}
    \centering
    \includegraphics{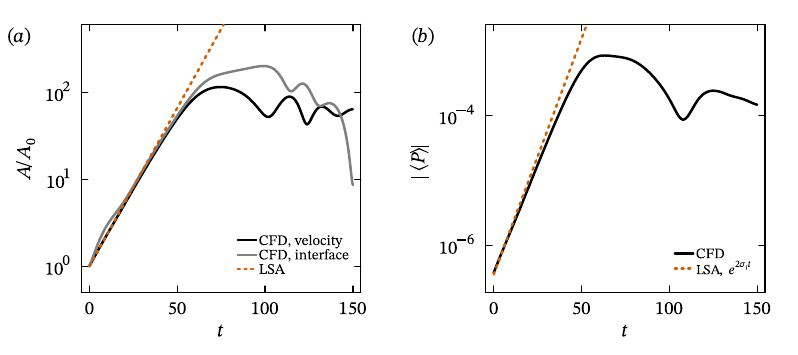}
    \caption{A simulation of case R seeded with the ridge mode $(m_\theta,m_z)=(9,3)$ only, against the viscous linear stability analysis: (a) the amplitude of the mode in the velocity and at the interface, against $\e^{\sigma_i t}$; (b) the magnitude of the production, $|\langle P\rangle|$, against $\e^{2\sigma_i t}$.}
    \label{fig:LSAFitRidge}
\end{figure}

\begin{figure}
    \centering
    \includegraphics{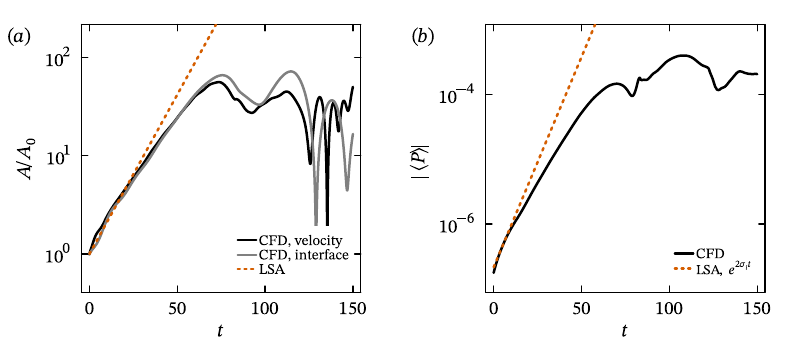}
    \caption{As figure~\ref{fig:LSAFitRidge}, for the coil mode $(m_\theta,m_z)=(2,6)$.}
    \label{fig:LSAFitCoil}
\end{figure}

The analysis linearises the governing equations of \S\ref{sec:numerics} about the frozen base flow (\ref{eq:qutheta})--(\ref{eq:quz}), written here as $V(r)=u_\theta$ and $W(r)=u_z$.
The velocity and pressure perturbations and the interface displacement $\zeta$ take the normal-mode form, cf.~(\ref{eq:LSAmodesM}),
\begin{align}
    \{\mathfrak{u}_r,\mathfrak{u}_\theta,\mathfrak{u}_z,\mathfrak{p}\} = \{F(r),G(r),H(r),Q(r)\}\,\e^{\mathrm{i}(\alpha z+m_\theta\theta-\sigma t)}&, \nonumber \\
    \zeta = \zeta_0\,\e^{\mathrm{i}(\alpha z+m_\theta\theta-\sigma t)}& \quad \text{at} \;\; r=\rc,
\end{align}
whose complex frequency $\sigma=\sigma_r+\mathrm{i}\sigma_i$ gives the angular frequency $\sigma_r$ and the growth rate $\sigma_i$.
In each fluid, $F$, $G$, $H$ and $Q$ then obey
\begin{align}
    -\mathrm{i}\omega F - \frac{2V}{r}G + \frac{\partial_r Q}{\rho} &= \frac{\nu}{\Rey}\left[\left(\mathcal{L}-\frac{1}{r^2}\right)F - \frac{2\mathrm{i}m_\theta}{r^2}G\right], \\
    -\mathrm{i}\omega G + \left(\partial_r V+\frac{V}{r}\right)F + \frac{\mathrm{i}m_\theta}{\rho r}Q &= \frac{\nu}{\Rey}\left[\left(\mathcal{L}-\frac{1}{r^2}\right)G + \frac{2\mathrm{i}m_\theta}{r^2}F\right], \\
    -\mathrm{i}\omega H + F\,\partial_r W + \frac{\mathrm{i}\alpha}{\rho}Q &= \frac{\nu}{\Rey}\mathcal{L}H, \\
    \partial_r F + \frac{F}{r} + \frac{\mathrm{i}m_\theta}{r}G + \mathrm{i}\alpha H &= 0, \label{eq:LSAcont}
\end{align}
where $\omega=\sigma-\alpha W-m_\theta V/r$ is the frequency seen by the base flow, $\mathcal{L}=\partial_r^2+r^{-1}\partial_r-m_\theta^2/r^2-\alpha^2$, and $\rho$ and $\nu=\mu/\rho$ are the density and kinematic viscosity of each fluid, relative to those of the surrounding fluid.

The modes are regular on the axis and vanish far from it.
On the axis they obey the regularity conditions of \citet{khorramiApplicationSpectralCollocation1989}: $F=G=\partial_rH=\partial_rQ=0$ for $m_\theta=0$, $F+\mathrm{i}m_\theta G=2\partial_rF+\mathrm{i}m_\theta\partial_rG=H=Q=0$ for $|m_\theta|=1$, and $F=G=H=Q=0$ otherwise.
For $|m_\theta|=1$, the condition $2\partial_rF+\mathrm{i}m_\theta\partial_rG=0$ is the limit of the continuity equation (\ref{eq:LSAcont}) as $r\to0$.
Far from the vortex the modes decay as $\e^{-\alpha r}$.

At the interface, $r=\rc$, the velocity is continuous and the interface moves with the fluid,
\begin{align}
    [F]=[G]=[H]&=0, \label{eq:LSAvel}\\
    -\mathrm{i}\omega\zeta_0&=F, \label{eq:LSAkin}
\end{align}
where $[\cdot]$ is the jump from the core to the surrounding fluid, and the stresses balance,
\begin{align}
    \left[\mu\left(\partial_r G-\frac{G}{r}+\frac{\mathrm{i}m_\theta F}{r}\right)\right] + \zeta_0\left[\mu\right]\partial_r\left(\partial_r V-\frac{V}{r}\right) &= 0, \label{eq:LSAtauT}\\
    \left[\mu\left(\partial_r H+\mathrm{i}\alpha F\right)\right] + \zeta_0\left[\mu\right]\partial_r^2 W &= 0, \\
    \left[-Q+\frac{2\mu\,\partial_r F}{\Rey}\right] - \zeta_0\left[\rho\right]\frac{V^2}{r} - \frac{2\mathrm{i}\zeta_0}{\Rey}\left[\mu\right]\left(\frac{m_\theta}{r}\left(\partial_r V-\frac{V}{r}\right)+\alpha\,\partial_r W\right) &= 0, \label{eq:LSAtauN}
\end{align}
in which the terms in $\zeta_0$ carry the jumps in the stresses of the base flow across the displaced interface.
The term $\zeta_0[\rho]V^2/\rc$ is the centrifugal buoyancy of the displaced interface, which no capillary term opposes, since surface tension is neglected.

Each fluid is discretised by Chebyshev collocation \citep{khorramiApplicationSpectralCollocation1989}.
The Chebyshev--Gauss--Lobatto points $\xi_j=\cos(j\pi/J)$, $j=0,\dots,J$, map linearly onto the core, $0\le r\le\rc$, and algebraically onto the surrounding fluid,
\begin{align}
    r=\rc+a\,\frac{1-\xi}{b+\xi}, \qquad b=1+\frac{2a}{L_\infty-\rc},
\end{align}
which puts half of the points within $a=3$ of the interface and the last one at $L_\infty=1000$, about 900 core radii out.
With $\alpha\ge0.56$ in the box, this outer boundary, where $F=G=H=Q=0$, acts as infinity.
Both fluids have a point at $r=\rc$, where the six conditions (\ref{eq:LSAvel}) and (\ref{eq:LSAtauT})--(\ref{eq:LSAtauN}) replace the three momentum equations of each fluid, while the continuity equation holds on both sides.
The values of $F$, $G$, $H$ and $Q$ at the points of both fluids, together with $\zeta_0$, form the vector $\boldsymbol{x}$, and the kinematic condition (\ref{eq:LSAkin}) closes the system for $\zeta_0$.
Then $\boldsymbol{x}$ obeys a generalised eigenvalue problem, $\mathsfbi{A}\boldsymbol{x}=\sigma\mathsfbi{B}\boldsymbol{x}$, which we solve with the QZ algorithm for every $(m_\theta,m_z)$ that fits the box, discarding the infinite eigenvalues that the singular $\mathsfbi{B}$ produces.
% The solver recovers the single-phase viscous solver of \citet{khorramiApplicationSpectralCollocation1989} at $\lrho=\lmu=1$, an inviscid two-phase solver as $\Rey\to\infty$ and, with surface tension but no flow, Rayleigh's capillary instability.
We use $J=40$ and 60 in the core and the surrounding fluid, and keep a mode only if its $\sigma$ agrees within $10^{-3}$ with that for $J=30$ and 45 or for 60 and 80.

Figure~\ref{fig:LSARM} maps the growth rate of every box mode over the matrix of the simulations, and the family of its fastest mode divides the matrix into three regimes.
Section~\ref{sec:anatomy} sorts the modes into these families by where their velocity amplitude peaks: inside $0.95\rc$ for core modes, within 5\% of $\rc$ for coil modes, and beyond $1.05\rc$ for ridge modes.
For light cores, the coil mode gives way to the ridge mode at a single well depth, $\Ri\approx0.04$ (\S\ref{sec:ExpModel}), whereas in heavier cores the core mode overtakes all.

Within its regime, each family responds differently to the density ratio and the swirl number.
The coil mode lives at the interface because it needs the density jump.
At $\lrho=1$ and $q=0$ the map is blank at $m_\theta=0$, since a Gaussian jet of a single fluid has no unstable axisymmetric mode: such a mode needs a turning point of $r^{-1}\partial_rW$ \citep{batchelorAnalysisStabilityAxisymmetric1962}, the counterpart for a jet of Rayleigh's inflection-point condition, whereas $r^{-1}\partial_rW=-2\e^{-r^2}$ rises monotonically.
Weighted by the density, however, $\rho\,r^{-1}\partial_rW$ falls by $0.57(1-\lrho)$ across the interface, and this step supplies the turning point.
The coil mode grows fastest at $\lrho=0.1$, at 0.130 for $q=0$, and weakens towards lighter cores (0.105 at $\lrho=10^{-3}$) and heavier ones (0.031 at $\lrho=0.7$).
Swirl slows it in light cores, from 0.130 to 0.110 at $\lrho=0.1$ as $|q|$ rises to 0.15, because the centrifugal buoyancy of the displaced interface opposes it, but not in heavier ones, where it rises from 0.078 to 0.109 at $\lrho=0.5$.
The ridge mode lives in the surrounding fluid, so it grows at nearly the same rate in every light core; that rate rises with the swirl, from 0.084 at $q=-0.15$ to 0.197 at $q=-0.4$, as the mode shortens from $(9,3)$ to $(15,11)$.
The core mode also grows with the swirl, and faster in heavier cores, from 0.196 at $\lrho=0.1$ to 0.263 at $\lrho=1$ for $q=-0.4$.
At $\lrho=1$, with no coil mode, the core mode leads at every swirl number.

We also apply the analysis to verify the numerical scheme by seeding the base flow of case R with the eigenfunction of a single mode, the ridge mode $(9,3)$ or the coil mode $(2,6)$, scaled to a velocity amplitude of 0.002.
The amplitude of the mode in the simulation follows from projecting the axial velocity and the volume fraction on it, $A=\left|\int u_z\,\e^{-\mathrm{i}(\alpha z+m_\theta\theta)}\dd{V}\right|$ and likewise for $f$.
The ridge mode follows the prediction: it grows at 0.081 over $t=5$--30, within 4\% of the predicted 0.084, rotates within 3\% of its predicted frequency, and its $|\langle P\rangle|$ grows as $\e^{2\sigma_i t}$ over three decades (figure~\ref{fig:LSAFitRidge}).
The coil mode rotates within 1\% of its predicted frequency but grows more slowly than predicted, at 0.062 over $t=5$--30 against 0.075, and at 0.051 over $t=40$--60, and its $|\langle P\rangle|$ falls ever further below $\e^{2\sigma_i t}$ from $t\approx10$ (figure~\ref{fig:LSAFitCoil}).

The coil mode falls behind because it draws on the axial velocity in a thin layer around the interface, where the mean flow departs from the base flow during the linear stage.
It is bound to this layer because the density step there supplies its turning point.
% The step carries a vorticity wave that travels against the flow, and the vorticity gradient of the jet in the surrounding fluid just outside, $1<r/\rc\lesssim1.4$, carries one that travels with it.
% The shear between them holds the two waves in phase, so that each amplifies the other.
The swirl tilts it into a helix of low $m_\theta$ (cf.~figure~\ref{fig:LSACaseShapes}), but its growth still rests on the axial velocity in this layer.
In contrast, the ridge mode is a helical instability of the swirling jet, centred further out, at $r/\rc\approx1.25$--1.35, where the mean flow stays close to the base flow for longer.
The swirl sets its growth rate, at 0.84--0.87 of the asymptotic $\sqrt{-2V\partial_r\Omega}$ of \citet{leibovichSufficientConditionInstability1983} at that radius, with $\Omega=V/r$, while the jet only sets the pitch of its helix, $\alpha/m_\theta=-\partial_r\Omega/\partial_rW$.
% A stability analysis of the mean flow of a random simulation of case R at $N=384$, frozen at successive times, confirms the difference.
% By $t=100$ the coil modes $(1,4)$ and $(2,5)$ slow from 0.065 and 0.072 to 0.044 and 0.046, within 0.004 of the simulation, while the ridge modes $(5,3)$ and $(7,3)$ lose only 0.003--0.005.
% Evolving the surrounding fluid alone reproduces the slow-down, through its axial velocity, while evolving the core alone changes $(1,4)$ by only 0.003.

\bibliographystyle{jfm}
\bibliography{vortex}

\end{document}